\documentclass[
  aps,
  prd,
  twocolumn,
  amsmath,
  amssymb,
  floatfix,
  footinbib
]{revtex4-2}

\usepackage[normalem]{ulem}
\usepackage{graphicx} 
\usepackage{dcolumn}     
\usepackage{bm}          
\usepackage{float}      
\usepackage[table,dvipsnames]{xcolor}
\usepackage{siunitx} 
\usepackage[utf8]{inputenc}
\usepackage{booktabs} 
\usepackage{graphicx} 
\usepackage{hyperref}
\usepackage{xr-hyper}   

\hypersetup{colorlinks=true, linkcolor=blue, citecolor=blue, urlcolor=blue}
\usepackage[utf8]{inputenc}
\usepackage[version=4]{mhchem}
\usepackage{amsmath}
\usepackage{amssymb}
\usepackage{multirow}
\usepackage[version=4]{mhchem}

\begin{document}

\title{
Interplay between structural, orbital and magnetic orders yields (anti-)altermagnetism in CaCrO$_3$
}
\title{
Metal-insulator transition and altermagnetism in CaCrO$_3$ \\
from the interplay of structural, orbital and magnetic orders  
}
\title{Effects of Orbital Order, Lattice Distortions, and Magnetic Order, on the Electronic Properties of Altermagnetic \ce{CaCrO3}}

\title{Effects of Orbital Order and Structural Distortions on the \\
Electronic Properties of Altermagnetic \ce{CaCrO3}}

\author{Alejandro González Pacheco}
\email{alejandro.gonzalez-pacheco@neel.cnrs.fr}
\affiliation{Univ. Grenoble Alpes, CNRS, Institut Néel, 25 Rue des Martyrs, 38042, Grenoble, France}

\author{Maxime Braun}
\affiliation{Univ. Grenoble Alpes, CNRS, Institut Néel, 25 Rue des Martyrs, 38042, Grenoble, France}

\author{Andrés Cano}
\affiliation{Univ. Grenoble Alpes, CNRS, Institut Néel, 25 Rue des Martyrs, 38042, Grenoble, France}

\author{Quintin N. Meier}
\email{quintin.meier@neel.cnrs.fr}
\affiliation{Univ. Grenoble Alpes, CNRS, Institut Néel, 25 Rue des Martyrs, 38042, Grenoble, France}

\date{\today}
\begin{abstract}
\ce{CaCrO3} is a nominal $d^2$ altermagnetic perovskite with $Pnma$ symmetry. It is known for its anomalous transport features, with both reported metallic and insulating features.  Using first-principles density-functional calculations, we identify an orbital-ordering instability in this material and we investigate its interplay with magnetic order and the octahedral tilts of the $Pnma$-perovskite. We show that orbital ordering induces a metal-insulator transition, and we further reveal a rich energy landscape containing several competing spin-orbital configurations. In particular, we distinguish configurations with C-type orbital ordering, which preserves $Pnma$ symmetry, and G-type orbital ordering, which lowers this symmetry to $P2_1/c$.
We further show how orbital ordering tends to increase the non-relativistic spin splitting in this material. We link this to the formation of large magnetic octupoles on the Cr sites. We further show that in the case of $G$-type orbital ordering, we obtain two non-zero octupole components, leading to the formation of $d+d$-wave nonrelativistic spin splitting.

\end{abstract}

\maketitle

\section{Introduction}

Altermagnets are a subclass of antiferromagnets with zero net magnetization yet macroscopic time-reversal symmetry breaking.
This is associated with the ferroic higher-order magnetic multipoles, such as octupoles or triakontadipoles~\cite{Hayami2019JPSJ,bhowalFerroicallyOrderedMagnetic2024,verbeekNonrelativisticFerromagnetotriakontadipolarOrder2024a,mcclartyLandauTheoryAltermagnetism2024,braun_symmetry_2026}and manifests in nonrelativistic, momentum-dependent spin splitting of the electronic states~\cite{Smejkal2022PRX_beyond,Altermagnetism,Hayami2019JPSJ,Spin_splitting_AFM,Ahn2019PRB,Krempasky2024Nature,Lee2024PRL,Reimers2024NatCommun}. 
Altermagnets thus combine the robustness against stray fields and fast dynamics of antiferromagnets with ferromagnet-like features, that enable spin-polarized and spin-splitter currents, tunneling magnetoresistance, and the anomalous Hall effect. 
This combination makes them attractive for spintronic applications~\cite{AFM_spintronics,Hall_effect_AFM,GonzalezHernandez2021PRL,Smejkal2022PRX_TMR,Feng2022NatElectron,Altermagnetism_new_frontiers}.

In this context, antiferromagnetic perovskite oxides provide a rich materials platform for altermagnetism, due to their structural flexibility. While the cubic parent phase is not altermagnetic, altermagnetism can be induced by structural distortions such as octahedral rotations or tilts ~\cite{Naka2021PRB,Bernardini2025JAP,AM_pnma,NRSS_perovskites}.  
Alternatively, altermagnetism can also be induced by the spontaneous formation of orbital order, if the resulting electronic anisotropy breaks symmetries that enforce the spin degeneracies
\cite{leebSpontaneousFormationAltermagnetism2024,Anti-Altermagnetism,Ji2026PRB}. However, according to Goodenough-Kanamori rules~\cite{Kugel-khomskii_model}, spins and orbitals generally adopt different ordering patterns with different propagation vectors. This leads to hidden, anti-altermagnetic spin textures in which the eventual splitting cancels \cite{Anti-Altermagnetism,matsudaMultiferroicCollinearAntiferromagnets2025, guoHiddenAltermagnetism2026}. Yet, an altermagnetic state can still be realized in special geometries \cite{Anti-Altermagnetism} or via the coupling to other structural distortions.
\cite{Ji2026PRB}.

Among perovskites, \ce{CaCrO3} provides a particularly interesting setting to address this interplay. It crystallizes in the $Pnma$ structure and develops C-type antiferromagnetic (C-AFM) order below $T_N\sim90$~K~\cite{GOODENOUGH_CaCrO3,CaCrO3_anomalous}, a combination that enables $d$-wave altermagnetism with a predicted sizable anomalous Hall conductivity~\cite{archive_Cacro3_AM,Altermagnetism_new_frontiers,Nguyen2023PRB}. Moreover, unlike most proposed altermagnetic perovskites, \ce{CaCrO3} lies close to the boundary between metallic and insulating behavior. Its ordered magnetic moment of $1.2~\mu_B$, substantially smaller than the nominal $2~\mu_B$ expected for Cr$^{4+}$, suggests a degree of electronic itinerancy. While optical conductivity and photoemission measurements support a correlated metallic state~\cite{CaCrO3_anomalous,ACrO3_properties,CaCrO3_AFM}, transport measurements have yielded both metallic and insulating-like behavior~\cite{Weiher1971JSSC,SrCrO3_CaCrO3_anomalous,CaCrO3_anomalous}.

This dichotomy between metallic and insulating nature is reminiscent of the behavior of the related cubic perovskite \ce{SrCrO3}~\cite{Gupta2013PRL,
SrCrO3_electronic,JT_MIT_SrCrO3,Anti-Altermagnetism,SrCrO3_strain_MIT_thinfilms}.  The behavior is rooted in the nominal  $d^2=t_{2g}^2e_g^0$ Cr$^{4+}$ electronic configuration, which effectively splits into $t_{2g}^2=d_{xy}^1d^1_{xz/yz}$ due to the crystal field ~\cite{Zhou2015PRB,Anisimov2002EPJB,deMedici2009PRL,Georges2013ARCMP}.
This leaves an itinerant $(d_{xz},d_{yz})$ orbital manifold, making it susceptible to orbital ordering. Such ordering can drive a metal-insulator transition and modify the magnetic order (or, conversely, magnetic order can influence orbital ordering~\cite{CaCrO3_anomalous,Chang2021MTC}). In \ce{SrCrO3}, these features have been explored through epitaxial strain~\cite{JT_MIT_SrCrO3,SrCrO3_strain_MIT_thinfilms}.
Here, we use first-principles calculations to identify orbital-ordering instabilities in \ce{CaCrO3}, map out the spin--orbital energy landscape as a function of $U$ and epitaxial strain, and investigate their consequences for metallicity and altermagnetism.

\begin{figure*}[t]
    \centering
    \includegraphics[width=0.8\linewidth]{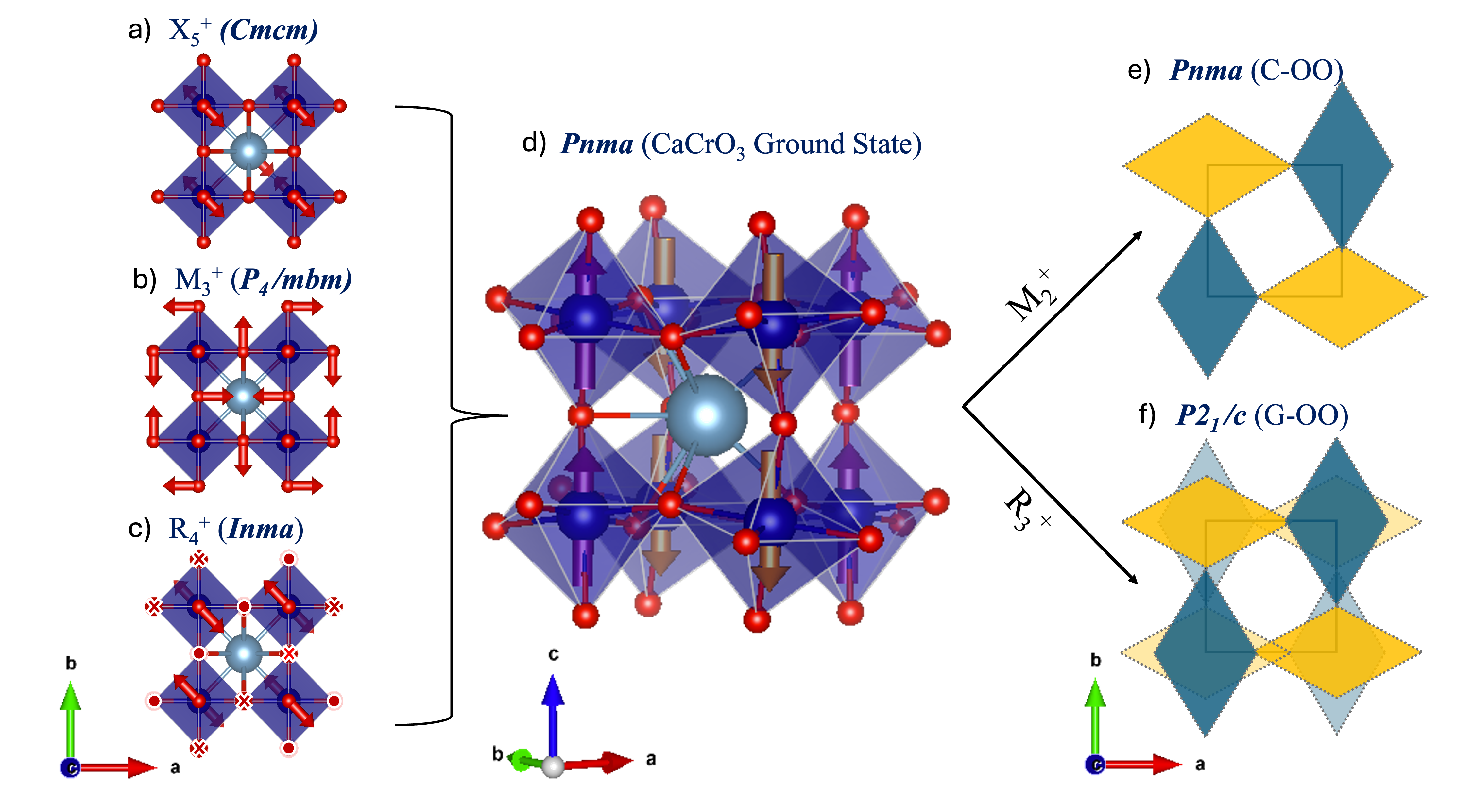}
    \caption{Structural characteristics of \ce{CaCrO3}. a,b,c) 
    Main individual distortion modes of the cubic $Pm\bar{3}m$ parent phase whose combination transforms the structure into $Pnma$: $X_5^+$, $M_3^+$, and $R_4^+$ (the symmetry subgroup induced by each mode is indicated in brackets). d) Experimental $Pnma$ C-AFM structure of \ce{CaCrO3}.
    e) Jahn-Teller distortion associated with C-type orbital order. This mode preserves the $Pnma$ symmetry. 
    f) Jahn-Teller distortion associated with G-type orbital order. This mode reduces the symmetry to $P2_1/c$. 
    }
    \label{fig:CaCrO3_phases}
\end{figure*}
\section{Methods and Computational details}
Density functional theory (DFT) calculations were performed using the Vienna \textit{Ab initio} Simulation Package (\textsc{vasp}) \cite{VASP_1,VASP_2,VASP_3,VASP_4}. Calculations for all phases were performed in the $Pnma$ (20 atoms) with conventional cell vectors, including those with $P2_1/c$ symmetry, to ensure a consistent reciprocal-space sampling and to facilitate direct comparison of the calculated band structures. A plane-wave cutoff of $700$ eV was used together with a $12\times8\times12$ Gamma-centered $k$-point mesh. For larger unit cells, the $k$-point meshes were reduced accordingly to preserve the reciprocal-space sampling density. We used pseudopotentials in which Ca $3s^2 3p^6 4s^2$, Cr $3p^6 3d^5 4s^1$, and O $2s^2 2p^4$ states were treated as valence electrons, together with the Perdew-Burke-Ernzerhof (PBE \cite{PBE}) exchange-correlation functional. 
Spin-polarized calculations were performed using the PBE+$U$ method in the Dudarev formulation \cite{Dudarev_DFT+U}. Within this scheme, only the effective interaction $U_{\mathrm{eff}}=U-J$ enters the total-energy functional. The effective Hubbard parameter applied to the Cr $3d$ states was varied between $U_{\mathrm{eff}} = 0$ and $3$~eV. Hereafter, $U$ refers to $U_{\mathrm{eff}}$. All calculations were performed using collinear magnetic moments and thus neglecting the effects of spin-orbit coupling. 
We considered A-AFM, C-AFM, and G-AFM configurations. 
In the A-AFM structure, the Cr moments are ferromagnetically aligned within the $ac$ plane and antiferromagnetically aligned along $b$. In the C-AFM structure, the coupling is antiferromagnetic within the $ac$ plane and ferromagnetic along $b$. The G-AFM configuration is antiferromagnetic along all three crystallographic directions.
Biaxial epitaxial strain was modeled in the 20-atom ($\sqrt{2}\times\sqrt{2}\times2$) orthorhombic cell, with the long axis $c$ normal to the film plane, corresponding to a pseudocubic (001)-oriented film. To compare all magnetic and orbital configurations and all values of $U$ on the same footing, the zero-strain reference is the  $Pnma$ C-AFM structure at $U=0$ ($a_0=5.324$, $b_0=5.384$, $c_0=7.423$~\AA). In the strain calculations, the in-plane lattice parameters were kept fixed while the out-of-plane lattice parameter and internal coordinates were fully relaxed.
The magnetic octupoles were computed using ProDenCeR~\cite{prodencer} from the magnetization density as
$\mathcal{O}_{ij}=\int r_i r_j
    \left[\rho_\uparrow(\mathbf r)-\rho_\downarrow(\mathbf r)\right]\,d^3r$. 
The integration was performed within a sphere of radius $1.06$~\AA{} 
centered on each Cr atom.

\begin{figure}[!t]
\centering
\includegraphics[width=\linewidth]{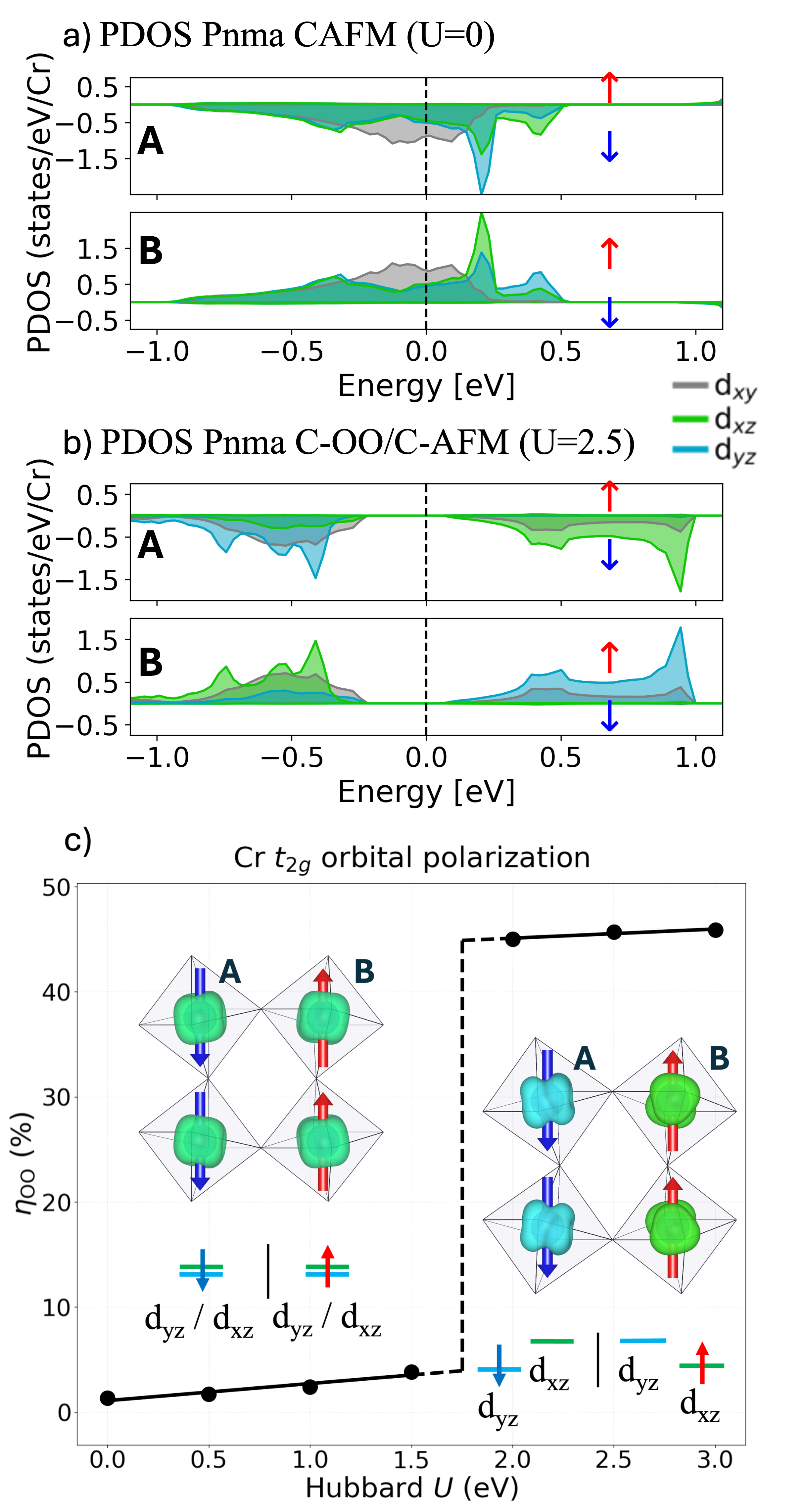}
\caption{Projected density of the $t_{2g}$ orbitals for the $Pnma$ C-AFM phase: a) U=0 (no OO and metallic character); b) U=2.5 (C-OO of $d_{xz}$ and $d_{yz}$ orbitals, with insulating character). c) Evolution of C-OO $\eta \%$ for $Pnma$ C-AFM, with respective representations of charge density projection in the non-OO case and the C-OO case.}
\label{fig:Orbital_ordering}
\end{figure}

\section{Results}

\subsection{Metal-insulator transition and orbital order}
We start by investigating the crystal structure of \ce{CaCrO3}.
Its $Pnma$ structure derives from the cubic $Pm\bar{3}m$ parent group (with Ca at $1a$ and Cr at $1b$) through three primary distortion modes belonging to the $R_4^+$, $M_3^+$, and $X_5^+$ irreducible representations (see Fig.~\ref{fig:CaCrO3_phases}). This is consistent with the calculated phonon spectrum of the cubic $Pm\bar{3}m$ phase (see Figure~S1 in the Supplemental Material). The $R_4^+$ mode describes out-of-phase rotations of the \ce{CrO6} octahedra about the $x$ and $z$ pseudocubic axes, the $M_3^+$ mode describes in-phase rotations about the pseudocubic $y$ axis, while the $X_5^+$ mode mainly involves antipolar displacements of the Ca ions, accompanied by antipolar oxygen displacements. 

\begin{table}[t]

    \begin{ruledtabular}
    \begin{tabular}{l c c}
        & \multicolumn{1}{c}{Theory} & \multicolumn{1}{c}{Experiment} \\
        && (\cite{CaCrO_exp_castillo} $\mid$ \cite{fluorination_CaCrO3}) \\
        \hline
        $R_4^+$ ($Cmcm$)   & 0.932  & 0.989 $\mid$ 0.956 \\
        $M_3^+$ ($P4/mbm$) & 0.781  & 0.711 $\mid$  0.776 \\
        $X_5^+$ ($Imma$)   & 0.403  & 0.379 $\mid$ 0.340 \\
        $R_5^+$ ($Cmcm$)   & 0.0928 & 0.129 $\mid$ 0.0629\\
        $M_2^+$ ($P4/mbm$) & 0.00770 & 0.0743 $\mid$ 0.00531\\
    \end{tabular}
    \end{ruledtabular}
    \caption{Amplitudes in \AA ~of the symmetry-adapted distortion modes of the $Pnma$ structure of \ce{CaCrO3} (and the symmetry subgroup they lead to), referenced to the cubic $Pm\bar{3}m$ parent phase, from two different experiments~\cite{CaCrO_exp_castillo,fluorination_CaCrO3} and from the present calculations. The Cr atoms (on inversion centers) do not contribute to any of the modes listed.}
    \label{tab:structural_modes}
    \end{table}

The mode amplitudes obtained from non-spin-polarized calculations agree well with those of the experimental structure, as summarized in Table~\ref{tab:structural_modes}. This Table also lists the amplitudes of the secondary $R_5^+$ and $M_2^+$ modes.
We note that the $M_2^+$ mode is a Jahn-Teller mode whose calculated amplitude is negligible, consistent with Ref.~\cite{fluorination_CaCrO3} but not with Ref.~\cite{CaCrO_exp_castillo}; we return to this mode below.

When it comes to magnetism, the C-AFM configuration yields the lowest-energy state with $Pnma$ symmetry for $U=0$. 
The relative energies of the other states are summarized in Table~\ref{tab:magnetic_orders}. This result agrees with previous DFT calculations \cite{ACrO3_properties} and the experimentally observed magnetic order \cite{CaCrO3_AFM,CaCrO3_anomalous,Metallic_CaCrO3}, providing a reference for our subsequent analysis.

Figure~\ref{fig:Orbital_ordering}(a) shows the calculated density of states (DOS), which indicates metallic behavior with a finite DOS at the Fermi level. However, moderate values of the Hubbard $U$ suffice to open a gap, driving the system into an insulating state. This is illustrated in Fig.~\ref{fig:Orbital_ordering}(a) for $U=2.5$~eV. 

\begin{figure*}[!t]
\centering
\includegraphics[width=\linewidth]{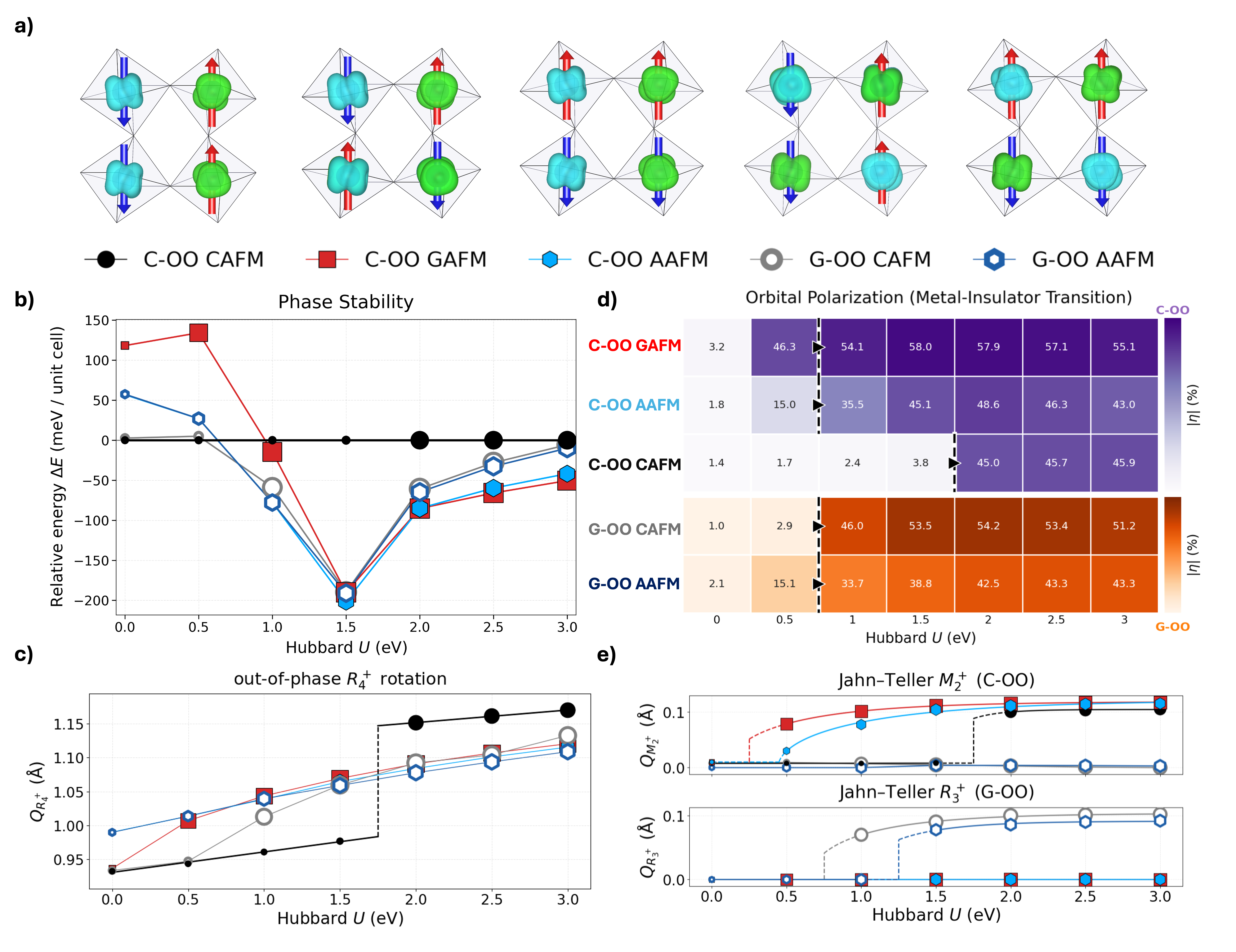}
\caption{Comparison of the competing magneto-orbital phases:
a) Calculated isosurfaces of the magnetization density for the different spin-orbital configurations at [electron density level], where teal and green signify the occupied orbital and the arrows indicate the sign of the magnetization.
b) Relative energies of the different configurations as a function of $U$, relative to Pnma (C-OO) C-AFM phase (expected ground state from experiments); c)$R_4^+$ mode of distortion amplitude evolution with U (C-OO C-AFM phase undergoes a drastic increase between 1.5 and 2 $eV$ U values, when OO occurs) d) Orbital-ordering parameters of the different phases as a function of $U$, together with the corresponding metal--insulator transitions (pictured with a black intermittent line); e) Jahn-Teller $M_2^+$ and $R_3^+$ distortion mode amplitudes evolution with U. Those amplitudes track the C-OO and G-OO order parameters, respectively.}
\label{fig:phase_comparison}
\end{figure*}

The orbital-resolved $t_{2g}$ DOS reveals that gap opening is associated with orbital ordering [Fig.~\ref{fig:Orbital_ordering}(a)]. We quantify this ordering using the orbital polarization
\begin{equation}
\eta=\frac{n_{xz}-n_{yz}}{n_{xz}+n_{yz}},
\end{equation}
where $n_{xz}$ and $n_{yz}$ denote the corresponding orbital occupations. Octahedral rotations differentiate the $d_{xy}$ orbital from the $d_{xz}/d_{yz}$ pair (this already broken degeneracy can be seen in the crystal field orbital energy representation in the Supplementary Material). At $U = 0$, the latter remain nearly degenerate and equally occupied despite the magnetic order ($\eta\simeq0$). Increasing $U$ lifts this local degeneracy, producing staggered $d_{xz}$ and $d_{yz}$ occupations on different Cr sites ($\eta_{\rm Cr2}=-\eta_{\rm Cr1} \neq0$), in a C-type pattern that is analogous to C-type AFM.[Fig.~\ref{fig:Orbital_ordering}(b)].
As shown in Fig.~\ref{fig:Orbital_ordering}(c), this C-type orbital order (C-OO) develops above $U=1.5$~eV, and is accompanied by an increase of the $M_2^+$ Jahn--Teller distortion to 0.1~$\AA$ [Fig.~\ref{fig:phase_comparison}(d)]. Interestingly, this value is comparable to the value reported in Ref.~\cite{CaCrO_exp_castillo},  motivating a further investigation of orbital order in this material.

\begin{table}[t]
    \centering

    \label{tab:magnetic_orders}
    \begin{ruledtabular}
    \begin{tabular}{l c c}
         
        Magnetic order & $\Delta E$ (meV/u.c) & Cr magnetic moment ($\mu_B$) \\
        \midrule
        Non-magnetic & 1390 & - \\
        G-AFM & 118 & 1.71\\
        A-AFM & 58.3 & 1.79\\
           C-AFM & 0 & 1.71 \\
    
    \end{tabular} 
    \end{ruledtabular}
     \caption{
     Relative energies of the non-magnetic and collinear
    antiferromagnetic configurations of $Pnma$ \ce{CaCrO3} at
    $U=0$, with their corresponding magnetic moment. Experimentally, the measured Cr magnetic moment is 1.2 $\mu_B$ \cite{CaCrO3_anomalous}. 
    }   
\end{table}

\subsection{Spin-orbital order landscape}
While C-AFM order in $Pnma$ \ce{CaCrO3} is consistent with experiment, the C-OO is unexpected from superexchange considerations. Within the Kugel-Khomskii model~\cite{Kugel-khomskii_model} and Goodenough-Kanamori rules~\cite{KANAMORI195987,goodenough_manganites}, ferro-orbital alignment favors antiparallel spins, whereas antiferro-orbital alignment favors parallel spins. Consequently, the coexistence of C-OO and C-AFM order is disfavored in this localized model, even though C-OO is allowed by $Pnma$ symmetry. This raises the question of whether alternative spin--orbital configurations become energetically favored alongside the orbital-order-driven metal--insulator transition [Fig.~\ref{fig:Orbital_ordering}]. To explore this, we consider G-type orbital order (G-OO) as an alternative to C-OO, and we extend the magnetic landscape beyond the experimental C-AFM order by adding the A-AFM and G-AFM configurations. For each combination, the lattice parameters and internal atomic positions are relaxed at several values of $U$. 

Fig.~\ref{fig:phase_comparison} summarizes the energetics and the structural characteristics of all the configurations for which the calculations converged. Above $U = 0.5$~eV, an $R_3^+$ Jahn--Teller distortion lowers the symmetry of the C-AFM phase from orthorhombic $Pnma$ to monoclinic $P2_1/c$. This distortion stabilizes a G-OO/C-AFM state that lies lower in energy than the $Pnma$ C-OO/C-AFM configuration, in agreement with Kugel-Khomskii picture~\cite{Kugel-khomskii_model}.

The remaining spin-orbital configurations compete closely and become nearly degenerate around $U = 1.5$~eV. At larger $U$, stronger electron localization favors C-OO combined with G-AFM or A-AFM order as the lowest-energy state, again pairing different spin and orbital patterns in agreement with Kugel-Khomskii superexchange [Fig.~\ref{fig:phase_comparison}(b)]. In all considered configurations, the onset of orbital order is accompanied by a metal--insulator transition [Fig.~\ref{fig:phase_comparison}(d)].

Figures~\ref{fig:phase_comparison}(c) and \ref{fig:phase_comparison}(e) show the evolution of the structural distortion modes with $U$. The octahedral-rotation amplitudes vary smoothly with $U$ in all phases except C-OO/C-AFM, which exhibits a pronounced jump in the R$_4^+$ rotation mode right at the emergence of orbital order [Fig.~\ref{fig:phase_comparison}(c); see Supplemental Material for a full mode comparison]. Strong octahedral distortions modify the Cr--O--Cr superexchange pathways and break the idealized cubic Kugel-Khomskii picture. This suggests that the structural relaxation of the octahedral rotation modes plays a decisive role in stabilizing C-OO/C-AFM beyond the idealized Kugel-Khomskii picture.

Similarly, the Jahn-Teller $M_2^+$ and $R_3^+$ modes are insights of the underlying orbital order parameters, though their amplitudes remain small [Fig.~\ref{fig:phase_comparison}(e)]. We note that the $M_2^+$ amplitude saturates to $\sim 0.1$~\AA, comparable to the experimental value reported in Ref.~\cite{CaCrO_exp_castillo} (see Table~\ref{tab:structural_modes}).

\paragraph{Strain control of the spin-orbital competition }

\begin{figure}[t!]
    \centering
    \includegraphics[width=0.975\linewidth]{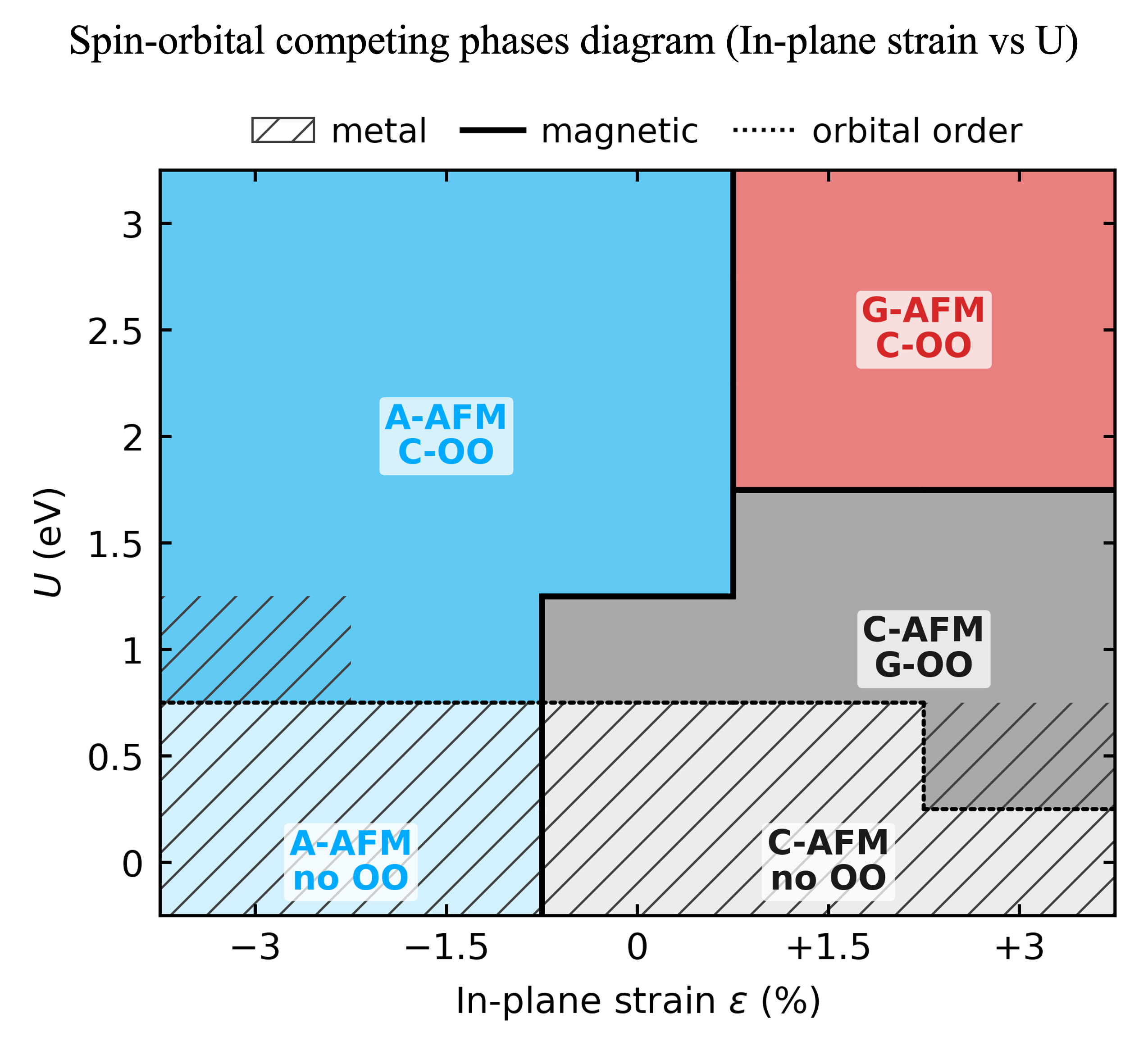}
    \caption{Phase diagram of \ce{CaCrO3} as a function of in-plane strain $\varepsilon$ and Hubbard $U$, showing the lowest-energy magnetic order (A-, C- or G-AFM) and orbital order (none, C-OO or G-OO). Hatched regions are metallic and unhatched regions are insulating. The initial point, unlike for the bulk phases, was the $Pnma$ C-AFM crystal lattice. The phase diagram is constructed from the strain-dependent energy and orbital-order data in the Supplemental Material.}
    \label{fig:strain}
\end{figure}

Given how close in energy the competing phases are, we apply epitaxial strain (see Methods for details) in order to examine the strain tunability of the system (Fig.~\ref{fig:strain}). Under tensile strain, the C-AFM phase remains stable, while the onset of orbital ordering shifts toward lower $U$, appearing already at $U\sim0.5$~eV at the largest strain value (3$\%$). At higher $U$ the magnetic order switches to G-AFM, which remains the most stable phase over the rest of the tensile side of the diagram.

On the other hand, under compressive strain, the most differential prediction is that the system transitions from C-AFM to A-AFM even at $U=0$~eV. With C-OO developing for $U\sim0.5$--$3.0$~eV. However, in contrast to epitaxial strain, compression downgrade the degree of orbital ordering in all phases (see Supplementary Material for details). 

The system remains metallic at low $U$ and becomes insulating together with the appearance of orbital order, in all phases. 

\begin{table*}[tb]
    \footnotesize
    \setlength{\tabcolsep}{2pt}
    \renewcommand{\arraystretch}{1.3}
    \begin{ruledtabular}
    \begin{tabular}{ccclccc}
        \multirow{2}{*}{\shortstack{Structure\\(Cr sites)}}
        & \multirow{2}{*}{Orbital order}
        & \multicolumn{2}{c}{Magnetic order}
        & \multicolumn{2}{c}{
            Spin splitting $E_\uparrow(\mathbf{k})-E_\downarrow(\mathbf{k})$}
        & \multirow{2}{*}{Examples} \\
        \cline{3-4}\cline{5-6}
        & & Dipole ($M$) & \multicolumn{1}{c}{Octupole ($\mathcal O$)} & AM & AAM & \\
        \hline
        \multirow{12}{*}{\shortstack{$Pnma$\\($4b$)}}
        & \multirow{12}{*}{None or C-OO}
        & \multirow{4}{*}{C-AFM}
        & F$\mathcal{O}_{xz}$
        & $k_xk_z$
        & -
        & \multirow{4}{*}{\ce{CaCrO3}} \\
        & & & A-AF$\mathcal{O}_{yz}$
        & - & $k_yk_z$ & \\
        & & & C-AF$\mathcal{O}_{x^2-y^2/z^2}$
        & - & - & \\
        & & & G-AF$\mathcal{O}_{xy}$
        & - & $k_xk_y$ & \\
        \cline{3-7}
        & & \multirow{4}{*}{G-AFM}
        & F$\mathcal{O}_{yz}$
        & $k_yk_z$ & -
        & \multirow{4}{*}{
            \shortstack[c]{
                $R$VO$_3$~\cite{Miyasaka2003PRB}\\
                \ce{CaMnO3}~\cite{Bernardini2025JAP}
            }} \\
        & & & A-AF$\mathcal{O}_{xz}$
        & - & $k_xk_z$ & \\
        & & & C-AF$\mathcal{O}_{xy}$
        & - & $k_xk_y$ & \\
        & & & G-AF$\mathcal{O}_{x^2-y^2/z^2}$
        & - & - & \\
        \cline{3-7}
        & & \multirow{4}{*}{A-AFM}
        & F$\mathcal{O}_{xy}$
        & $k_xk_y$
        & -
        & \multirow{4}{*}{\ce{LaMnO3}~\cite{Murakami1998PRL}} \\
        & & & A-AF$\mathcal{O}_{x^2-y^2/z^2}$
        & - & - & \\
        & & & C-AF$\mathcal{O}_{yz}$
        & - & $k_yk_z$ & \\
        & & & G-AF$\mathcal{O}_{xz}$
        & - & $k_xk_z$ & \\
        \hline
        \multirow{6}{*}{\shortstack{$P2_1/c$\\($2c$, $2d$)}}
        & \multirow{6}{*}{G-OO}
        & \multirow{3}{*}{%
            \shortstack{
                C-AFM\\
                {[(AF,AF)M]}
            }}
        & (F,F)$\mathcal{O}_{xz/yz}$
        & $(\alpha k_x+\beta k_y)k_z$
        & - & \multirow{3}{*}{$R$VO$_3$~\cite{Miyasaka2003PRB}} \\
        & & & (AF,AF)$\mathcal{O}_{xy}$
        & - & $1$ & \\
        & & & (AF,AF)$\mathcal{O}_{x^2-y^2/z^2}$
        & - & $1$ & \\
        \cline{3-7}
        & & \multirow{3}{*}{%
            \shortstack{
                A-AFM\\
                {[(F,F)M, $M_\mathrm{total}=0$]}
            }}
        & (F,F)$\mathcal{O}_{xy}$
        & 
        & \multirow{3}{*}{-}
        & \multirow{3}{*}{} \\
        & & & (F,F)$\mathcal{O}_{x^2-y^2/z^2}$
        & $1$ & & \\
        & & & (AF,AF)$\mathcal{O}_{xz/yz}$
        & & & \\
    \end{tabular}
    \end{ruledtabular}
    \caption{
    Summary of the spin-orbital orders together with the leading
    momentum dependence of the spin splitting as well as candidate materials.
    F and AF denote ferro and antiferro order respectively. 
    In $Pnma$, the A-, C-, and G-AF prefixes specify sign patterns of the octupoles on the four Cr sites,analogous to the corresponding
    magnetic orders with $y$ as the stacking axis. 
    In $P2_1/c$,
    F and AF refer to equal and opposite signs within each set of 
    Wyckoff positions ($2c$, $2d$) and magnitudes generally differ between
    them. 
    $\mathcal{O}_{ij}=\int r_i r_j m(\mathbf{r})\,d^3r$, where
    $m(\mathbf{r})$ is the local magnetization. 
    The cartesian axes for octupolar components are defined with respect to the orthorhombic standard setting.
    The expressions for the spin splitting of the electronic-state dispersion $E_\uparrow(\mathbf{k})- E_\downarrow(\mathbf{k})$ apply in the $k\to 0$ limit near Brillouin-zone center, with band-dependent coefficients omitted ($\alpha$ and $\beta$ are independent parameters). AM and AAM denote altermagnetic and
    antialtermagnetic features respectively. 
    AAM terms describe compensating contributions from two altermagnetic sublattices,
    each containing both spin directions. Representative compounds are listed in the final column. (See Suplementary Material for more details about the symmetry classification and multipole decomposition)}
    \label{tab:AM_classification}
    \label{tab:symmetry}
\end{table*}

\begin{figure*}[t]
    \centering
    \includegraphics[width=1.0\linewidth]{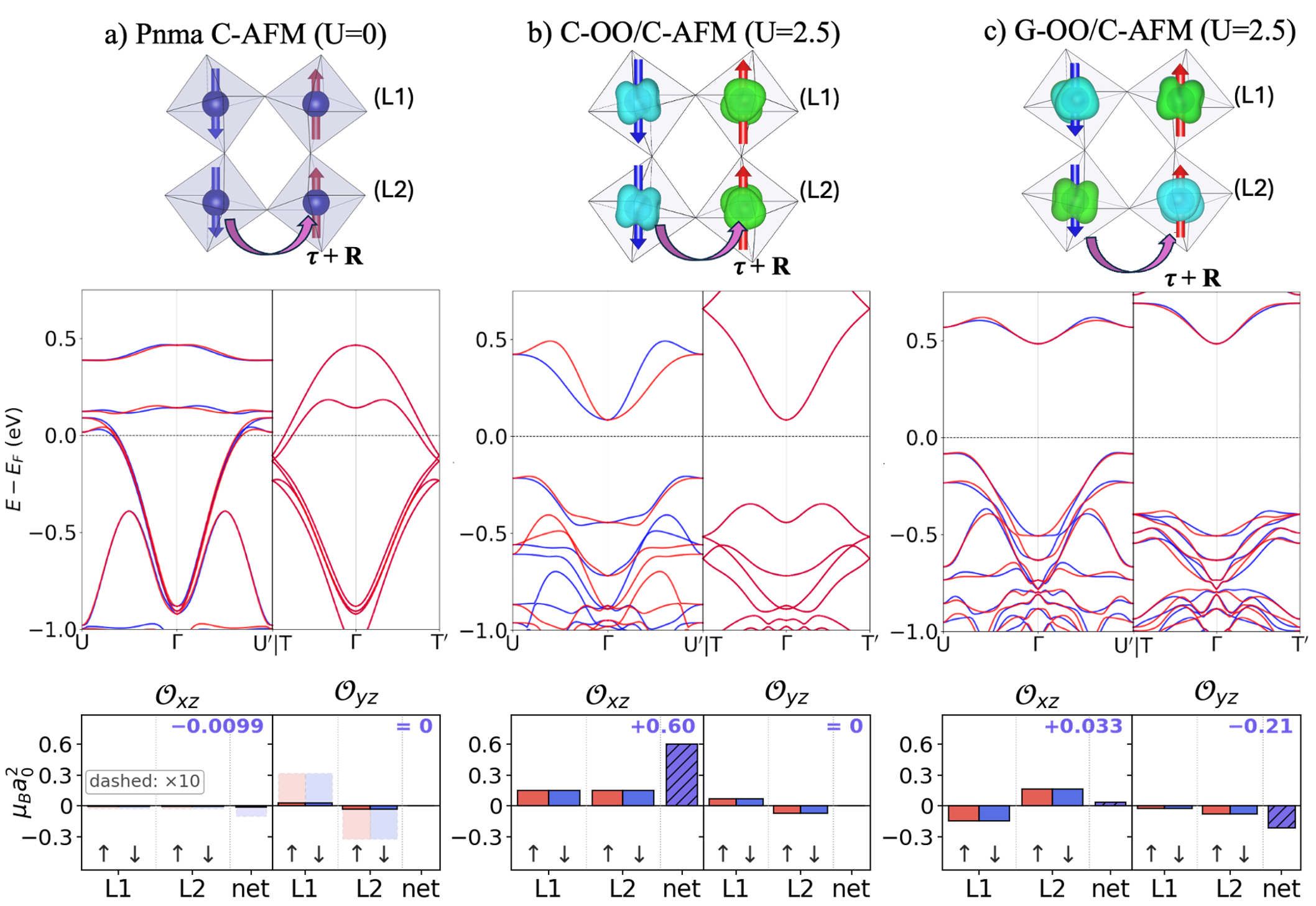}
    \caption{Spin-resolved band structure of the $Pnma$ C-AFM phase. (a) Altermagnetic texture due to octahedral distortions on \ce{CaCrO3} without orbital order($U=0$); (b) enhancement of altermagnetic spin-splitting due to the cooperative action of C-OO, as shown in the increase of octupolar amplitude; c) ferri-altermagnetic texture in G-OO/C-AFM, the magnetic octupoles show antiferro-order per layer but small net ferro.
    The reciprocal space path corresponds to $k_x,k_z$ [$U(\tfrac12,0,\tfrac12)$-$\Gamma$-$U'(-\tfrac12,0,\tfrac12)$] and $k_y,k_z$ [$T(0,\tfrac12,\tfrac12)$-$\Gamma$-$T'(0,-\tfrac12,\tfrac12)$] planes.}
    \label{fig:COO_CAFM_AM}
\end{figure*}
\subsection{Altermagnetism}
\label{sec:altermagnetism}
We now analyze the altermagnetic properties across the spin--orbital landscape of \ce{CaCrO3}. Whether a given phase is altermagnetic is dictated by its spin space group~\cite{Chen2024PRX,Xiao2024PRX,Jiang2024PRX}, which combines the crystal symmetry with the Cr spin arrangement. For altermagnetism to occur, the spin-up and spin-down sublattices must be related by a symmetry operation that is neither a pure translation nor inversion~\cite{Altermagnetism}.

In the $Pnma$ symmetry, the four Cr atoms occupy the $4b$ Wyckoff site. These four atoms are related only by screw rotations and glide reflections, and not by inversion or lattice translations. Consequently, the A-, C-, and G-AFM phases are all altermagnetic, due to the intrinsic octahedral rotations of the system, but each exhibits a distinct spin-splitting symmetry. The same symmetry considerations allow for the ferroic order of a different magnetic octupole component, which indicates the corresponding spin-split reciprocal space paths. (see Supplemental Material for details and Ref.~\cite{NRSS_perovskites}).

In addition to the net ferroically ordered octupolar component, the symmetry on the Cr site allows for all the other local octupolar contributions to be nonzero, but they are ordered antiferroically. Their ordering patterns on the four Cr sites are labeled $A$, $C$, or $G$ in Table~\ref{tab:AM_classification}, in analogy to the magnetic orders. The components, $\mathcal{O}_{x^2-y^2}$ and $\mathcal{O}_{3z^2-r^2}$ always follow the antiferromagnetic dipole ordering and are therefore of less direct relevance to the symmetry analysis of the spin splitting. We will discuss the remaining octupolar components and their connection to the spin splitting in more detail below.

By contrast, the symmetry breaking associated with G-OO into the $P2_1/c$ space group splits the $4b$ sites into two inequivalent ones, $2c$ and $2d$ (see table~\ref{tab:AM_classification}). Within each Wyckoff site, two Cr positions remain related by a screw rotation or glide reflection (see Supplemental Material).
The consequence of this inequivalency will be developed further in the following subsections.

\begin{figure}[t]
    \centering
    \includegraphics[width=0.945\linewidth]{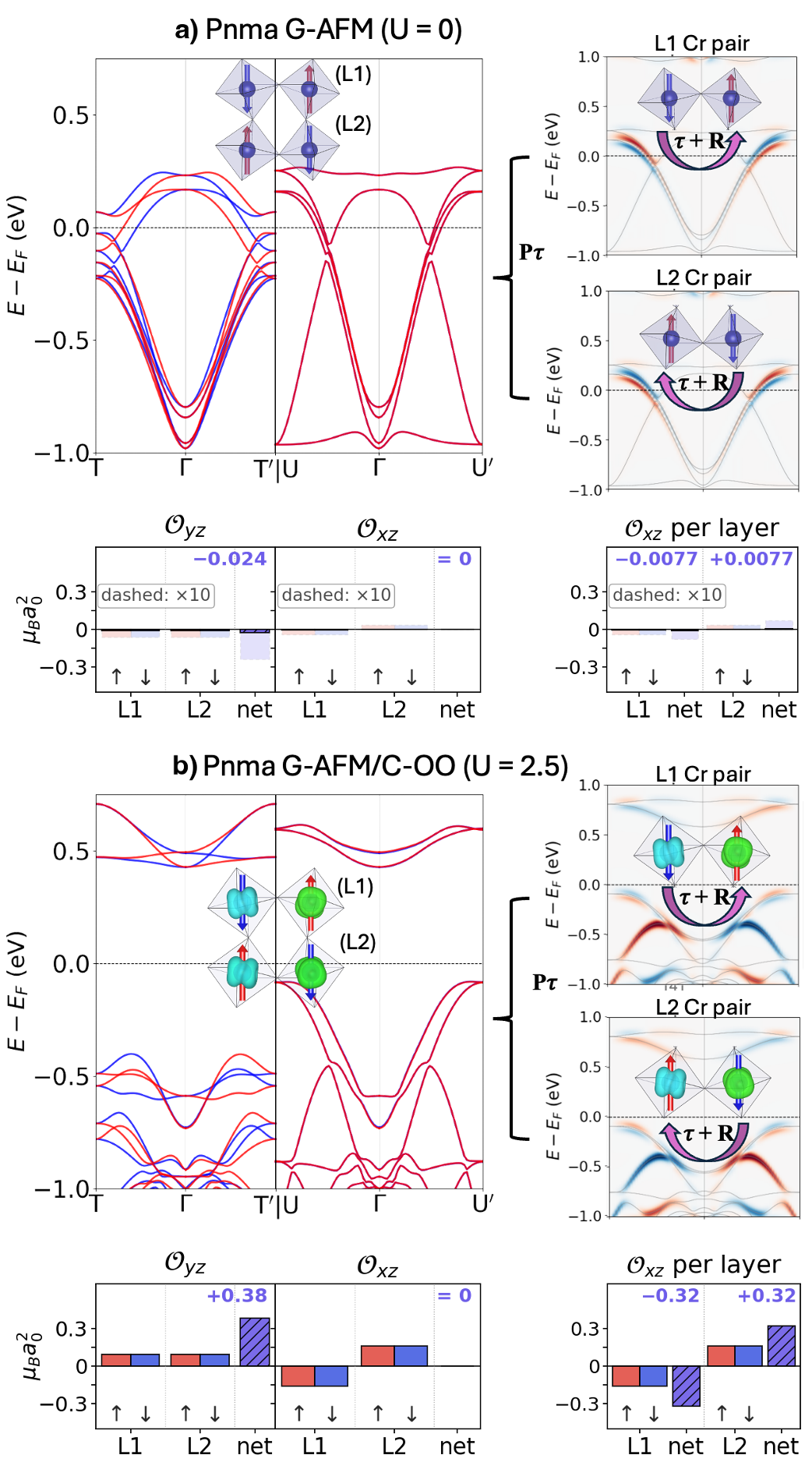}
    \caption{Spin-resolved band structures of different phases (a) $Pnma$ C-AFM (no OO) on the reciprocal space path corresponding for the undeveloped G-OO pattern; (b) $P2_1/c$ C-AFM (G-OO) ferri-altermagnetic texture spin-splitting, translation is broken between altermagnetic sublattices due to the development of $R_3^+$ Jahn-Teller mode; (c) $Pnma$ G-AFM (no-OO), on the reciprocal space path corresponding for an undeveloped C-OO, slight anti-altermagnetic texture due to already distorted octahedra; (d) $Pnma$ G-AFM (C-OO), anti-altermagnetic texture is highly enhanced by the appearance of OO, which amplifies the rotation relation between adjacent sites with orthogonal orbitals. In both cases reciprocal space path corresponds to $k_x,k_z$ plane [$U(\tfrac12,0,\tfrac12)$-$\Gamma$-$U'(-\tfrac12,0,\tfrac12)]$}
    \label{fig:anti-ferri_AM}
\end{figure}

\subsubsection{C-AFM and the effect of orbital order}
We first consider the experimentally reported C-AFM order of \ce{CaCrO3} using DFT+$U$ calculations. At $U = 0$, in the absence of orbital order, the system is metallic with $Pnma$ symmetry, in which all four Chromium are symmetry-equivalent ($4b$ site). The resulting $d$-wave altermagnetism gives a modest maximum spin splitting of 79~meV along $U$--$\Gamma$--$U'$ (reciprocal space path related to the ferro-ordered $\mathcal{O}_{xz}$)[Fig.~\ref{fig:COO_CAFM_AM}(a); see Supplemental Material for details].

Upon increasing $U$, the system develops orbital order. The alternating occupation of the $d_{xz}$ and $d_{yz}$ orbitals generates local electric quadrupoles that, in combination with the local magnetic dipoles, induces a large magnetic octupole. In the absence of octahedral rotations, this produces a pure $\mathcal{O}_{xz}$\footnote{We note that $\mathcal{O}_{xz}$ component, the orthorhombic setting corresponds to $\mathcal{O}_{x_{pc}^2-y_{pc}^2}$ in the pseudocubic setting in which the $t_{2g}$ orbitals are conveniently defined} component on each Cr site, which orders ferroically in the case of C-AFM/C-OO. Here, considering the orthorhombic $Pnma$ setting, orbital ordering indeed induces a large ferroic component $\mathcal{O}_{xz}$, leading to an increase of around two orders of magnitude of the net octupole [Figs.~\ref{fig:COO_CAFM_AM}(a) and (b), bottom panels]. Correspondingly, the maximum spin splitting around the fermi level increases to 289~meV [Fig.~\ref{fig:COO_CAFM_AM}(a) and (b), middle panel]. A similar relationship between the size of the octupole and the magnitude of the spin splitting was pointed out by Ref.~\cite{multipole_AM}.

The emergence of C-OO also enhances the antiferroically ordered $\mathcal{O}_{yz}$ and $\mathcal{O}_{xy}$ local contributions,  which are linked to the rotations of the OO-induced octupole. 
For these components, we can define two altermagnetic sublattices, where each sublattice shows no net dipole, but carries a finite net $\mathcal{O}_{yz}$ or $\mathcal{O}_{xy}$ contribution (L1 and L2 in Fig~\ref{fig:COO_CAFM_AM}). This means that no net spin splitting is allowed, yet the existence of two opposite sublattices leads to hidden antialtermagnetic features \cite{Anti-Altermagnetism}.
 
In contrast, for the more energetically favored $P2_1/c$ G-OO/C-AFM configuration, we observe a smaller spin splitting in the $k_xk_z$ plane.

We point out that the magnitude of the local ferro-octupolar contributions in G-OO remains comparable to those of C-OO [Fig.~\ref{fig:COO_CAFM_AM}(c), bottom panel]. This is because in both cases, the amplitude of the orbital ordering $\eta\%$ is similar, which makes for a comparable local octupole on each Cr. Unlike in the C-OO/C-AFM case, in the G-OO/C-AFM case in the absence of any octahedral distortion the octupolar order would be fully antiferroic, and thus have no net octupolar component. In the $P2_1/c$ space group,  the four equivalent Cr sites split into two pairs of two Cr atoms, 2$c$ and 2$d$, corresponding to the L1 and L2 layers in figure~\ref{fig:COO_CAFM_AM}. Accordingly, C-AFM pattern split into two non-equivalent AFM parts, which is indicated as (AF,AF)M in Table~\ref{tab:AM_classification}.

For the $\mathcal{O}_{xz}$ component, the antiferro contributions of the two layers do not compensate each other, unlike the $\mathcal{O}_{yz}$ component in the $Pnma$ C-OO/C-AFM phase [Fig.~\ref{fig:COO_CAFM_AM}(b), bottom panel]. Likewise, for the ferro-ordered $\mathcal{O}_{yz}$ component, the two layers have inequivalent amplitudes because of the monoclinic symmetry.
The coexistence of both these ferri-ordered octupolar components implies a qualitative change in the corresponding spin texture, better described as ferri-altermagnetism. The $k_z=0$ plane is a common nodal plane and therefore remains nodal in the presence of both components. However, the $k_x=0$ and $k_y=0$ planes are no longer individually protected, and only their intersection remains symmetry-enforced in a nodal line defined at $k_z$.  
The resulting spin splitting takes the form $\Delta E_n(\mathbf{k}) = k_z(\alpha_n k_x + \beta_n k_y)$, where $\alpha_n$ and $\beta_n$ describe the $d_{xz}$- and $d_{yz}$-wave contributions for band $n$ \cite{Jang2026} (see Fig~S7 in Supplementary Material).
This provides a fundamental distinction from the C-OO/C-AFM configuration and motivates the term $d+d$ altermagnetism.

\subsubsection{Orbital-order effects in G-AFM and A-AFM phases}
Within $Pnma$, both G-AFM and A-AFM exhibit altermagnetic spin splittings of different symmetries from that of C-AFM (Table~\ref{tab:AM_classification}). The effect of orbital order on these splittings also differs substantially.

For G-AFM, the octahedral rotations give rise to a finite ferroic $\mathcal{O}_{yz}$ and a corresponding $d_{yz}$-wave altermagnetic spin splitting already in the absence of orbital order. Upon the onset of C-OO, the magnitude of the ferroic $\mathcal{O}_{yz}$ increases substantially, whereas the spin splitting of the valence bands along $\Gamma$--$T$ remains comparable to that of the non-OO phase [Figs.~\ref{fig:anti-ferri_AM}(c) and (d)].
This contrasting behavior illustrates that the magnitude of a single magnetic octupole is insufficient to quantitatively predict the amplitude of the altermagnetic spin splitting. 

However, we show the pronounced effect of C-OO in the hidden anti-altermagnetic splitting texture. In the absence of orbital order, the octahedral rotations induce a small antiferroic $\mathcal{O}_{xz}$ component. The corresponding $d_{xz}$-wave spin splittings cancel in the bulk but is revealed by projecting the electronic states onto the individual layers along $U$--$\Gamma$--$U'$ [Fig.~\ref{fig:anti-ferri_AM}(c)].
When C-OO sets in, the antiferroic $\mathcal{O}_{xz}$ component increases strongly as expected from the previous section. Accordingly, we find that the associated hidden splitting is strongly enhanced as is shown by the layer-projected band structures in [Fig.~\ref{fig:anti-ferri_AM}(d)].

A similar effect occurs in the C-OO/A-AFM (not shown here).
Finally, for G-OO/A-AFM, the space group is reduced again to $P2_1/c$ with two non-equivalent Wyckoff positions 2$c$ and 2$d$. Accordingly, 
the A-AFM pattern splits into two non-equivalent FM layers, which we denote as (F,F)M.
The fact that the net magnetization remains zero makes the system  a compensated ferrimagnet with s-wave spin splitting (see Supplementary Material for details). All these results are summarized in Table~\ref{tab:AM_classification}, all the full band structures are present in the Supplementary Material.

\section{Discussion and conclusions}

Using DFT+$U$, we have investigated the interplay between magnetic order, orbital order, and lattice distortions in \ce{CaCrO3}, as a function of $U$ and epitaxial strain. For low $U$, we recover the experimentally observed metallic C-AFM ground state with $Pnma$ symmetry~\cite{CaCrO3_AFM,CaCrO3_anomalous,Metallic_CaCrO3,CaCrO_exp_castillo}. With increasing $U$, the metallic state gives way to an insulating, orbitally ordered one, with alternating occupation of the Cr $d_{xz}$ and $d_{yz}$ orbitals. We find two main orbital ordered phases,  C-OO, compatible with the orthorhombic $Pnma$ space group, and G-OO which lowers the symmetry to monoclinic $P2_1/c$. 

The energy landscape also shows several competing spin-orbital configurations. Upon further increasing in $U$, the ground state eventually transforms into a G-AFM/C-OO configuration. We note that analogous C-AFM/G-OO and G-AFM/C-OO phases have both been reported in the isoelectronic $d^2$ and isostructural vanadates \ce{$R$VO3}\cite{Vanadates_OO_Lattice,Vanadates_OO}.
The existence of both metallic and insulating solutions for the C-AFM helps explain the long-standing debate over the electronic ground state of CaCrO3. While recent DFT+DMFT calculations support a strongly correlated metallic state driven by Hund's physics~\cite{archive_Cacro3_AM}, the insulating localized G-AFM/C-OO, stabilized at larger U, is also consistent with predictions from recent hybrid-functional calculations~\cite{Chang2021MTC,Reehuis2006CrystalStructureHighfield}. 

We highlight, in particular, the G-OO pattern that may appear along with the experimentally reported C-AFM order \cite{CaCrO3_anomalous,CaCrO3_AFM} as the ground state of the system. Direct experimental evidence of orbital ordering in \ce{CaCrO3} could therefore be decisive in establishing this ground state.
Previously, Komarek \emph{et al.}~\cite{CaCrO3_anomalous} searched for superstructure reflections associated with G-OO but found none within their experimental sensitivity. However, as demonstrated for monoclinic \ce{YVO3}~\cite{Reehuis2006CrystalStructureHighfield}, the weak structural reflections are hard to detect in powder diffraction, motivating further single-crystal neutron diffraction measurements on \ce{CaCrO3}. Thus, we hope that our work motivates additional investigations on the possible G-orbital ordered ground state for \ce{CaCrO3}.

In order to explore further the spin-orbital energy landscape, we look at the effect of biaxial strain. We find that tensile biaxial strain facilitates the orbital ordering, while not changing the magnetic order. Conversely, compressive strain both decreases the orbital ordering, increasing the metallic window. We further predict a change from C- to A-AFM order, similar to the observed for \ce{SrCrO3}~\cite{ SrCrO3_strain_MIT_thinfilms}.

Further, we have investigated how orbital order modifies the altermagnetic spin splitting in \ce{CaCrO3}~\cite{archive_Cacro3_AM,Altermagnetism_new_frontiers,Nguyen2023PRB,NRSS_perovskites}. We show that orbital ordering strongly enhances the local magnetic octupoles, whose ordering patterns govern the symmetry of the resulting spin splitting. In the C-AFM case, the onset of C-OO induces a large ferro-ordered $\mathcal{O}_{xz}$ octupole component, which is reflected in a strong increase of the amplitude of the spin splitting.
In the predicted case of G-OO/C-AFM, we find that octupolar contributions driven mainly by the orbital order are primarily antiferroically ordered.
However, the loss of symmetry between the different sites allows for a net $d_{xz}$ and $d_{yz}$ contribution, giving rise to $d+d$-wave altermagnetism. In the G-AFM and A-AFM phases, C-OO primarily enhances the hidden anti-altermagnetic splitting that is induced by the antiferroic ordering of the induced magnetic
octupoles~\cite{braun_symmetry_2026,Anti-Altermagnetism}.

In Ref.~\cite{multipole_AM} it is demonstrated using constrained multipole calculations, that a linear increase of the octupoles leads to an almost linear increase in the spin splitting of the electronic bands. Here we show that the onset of orbital order increases the size of the octupoles by a factor of 10-100, which leads to a large increase in the electronic band splitting. However, the increase of the splitting tends to be less than linear. This might be rooted in the strong electronic reconstruction of the material at the onset of orbital order.

Our symmetry-based classification and analysis of the spin-orbital landscape of CaCrO$_3$ is general and can be extended to other perovskites with a $Pnma$ parent structure.
It is particularly relevant for the rare-earth vanadates $R$VO$_3$, in which both the monoclinic C-AFM/G-OO phase and the orthorhombic G-AFM/C-OO phases are realized~\cite{Miyasaka2003PRB,Vanadates_OO,Reehuis2006CrystalStructureHighfield}.
Another interesting case would be \ce{LaMnO3} or \ce{KCuF3}, in which C-OO/A-AFM is realized. In both cases, the orbital-ordering degrees of freedom involve $e_g$ rather than $t_{2g}$ orbitals, and coexist with A-type
antiferromagnetism~\cite{Murakami1998PRL}. The classification also applies to G-AFM perovskites without orbital degeneracy, including \ce{CaMnO3} and the orthoferrites~\cite{Bernardini2025JAP}. These latter systems show no spontaneous orbital ordering per se, but allow for the same octupoles that might be enhanced by other structural features, like an increase in rotations \cite{NRSS_perovskites}. 

Our work thus demonstrates how orbital ordering and structural distortions can be exploited to tune the magnetic octupoles and nonrelativistic spin splitting in \ce{CaCrO3}, and, by extension, in a large variety of perovskites that share its structural and/or orbital features.

\section{Acknowledgments}
We thank A. Carta and M. Mourad for helpful discussions.
This work is supported by the France 2030 government investment plan managed by the French National Research Agency under grant reference PEPR SPIN–MALT (ANR-24-EXSP-0006). Computational resources were provided by the GRICAD supercomputing center of Université Grenoble Alpes and GENCI Grant No. 2025-AD010916740.

\bibliography{references_aps}
\bibliographystyle{apsrev4-2}

\end{document}


\title{
Supplementary Information for "Effects of Orbital Ordering and Structural Distortions on the Electronic Properties of Altermagnetic \ce{CaCrO3}"
}
\author{Alejandro González Pacheco}
\email{alejandro.gonzalez-pacheco@neel.cnrs.fr}
\affiliation{Univ. Grenoble Alpes, CNRS, Institut Néel, 25 Rue des Martyrs, 38042, Grenoble, France}

\author{Maxime Braun}
\affiliation{Univ. Grenoble Alpes, CNRS, Institut Néel, 25 Rue des Martyrs, 38042, Grenoble, France}

\author{Andrés Cano}
\affiliation{Univ. Grenoble Alpes, CNRS, Institut Néel, 25 Rue des Martyrs, 38042, Grenoble, France}

\author{Quintin N. Meier}
\email{quintin.meier@neel.cnrs.fr}
\affiliation{Univ. Grenoble Alpes, CNRS, Institut Néel, 25 Rue des Martyrs, 38042, Grenoble, France}

\date{\today}
\maketitle
\section{$CaCrO_3$ phonons and mode decomposition}
\begin{figure}[H]
    \centering
    \includegraphics[width=0.90\textwidth]{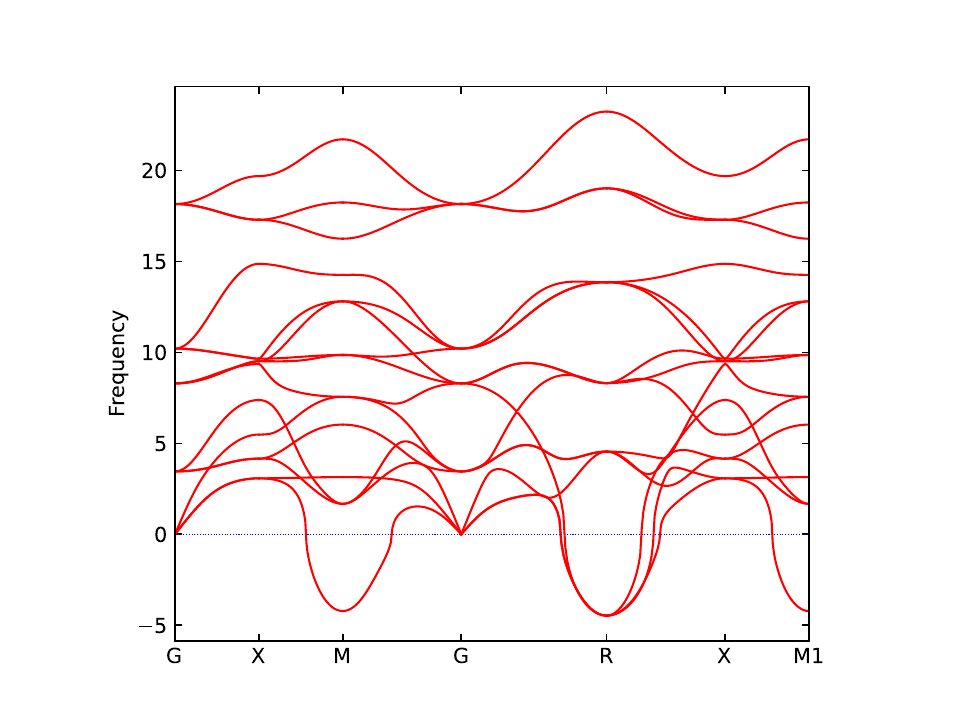}
    \caption{
    Phonon dispersion of cubic $Pm\bar{3}m$ \ce{CaCrO3}.
    Imaginary frequencies indicate dynamical instabilities of the
    cubic reference structure. In particular, unstable modes at the
    $M$ and $R$ points are associated with the octahedral-rotation
    distortions that contribute to the stabilization of the
    orthorhombic $Pnma$ phase.
    }
    \label{fig:SI_phonons_Pm3m}
\end{figure}
\clearpage

\section{Structure of the (non) orbital-order phases}

\begin{table}[H]
\centering
\label{tab:si_structures}
\small
\setlength{\tabcolsep}{4pt}
\begin{tabular}{l|ll|ll|ll}
\toprule
Magnetic order & \multicolumn{2}{c}{$Pnma$ no-OO ($U=0$)} & \multicolumn{2}{c}{$Pnma$ C-OO ($U=2.5$~eV)} & \multicolumn{2}{c}{$P2_1/c$ G-OO ($U=2.5$~eV)} \\
\cmidrule(lr){2-3}\cmidrule(lr){4-5}\cmidrule(lr){6-7}
\midrule
\multirow{11}{*}{C-AFM} & $a$ & 5.3838 & $a$ & 5.4427 & $a$ & 5.4257 \\
 & $b$ & 7.4232 & $b$ & 7.5173 & $b$ & 7.4859 \\
 & $c$ & 5.3238 & $c$ & 5.3150 & $c$ & 5.3380 \\
 & $\alpha,\beta,\gamma$ & 90$^\circ$ & $\alpha,\beta,\gamma$ & 90$^\circ$ & $\gamma$ & 90.28$^\circ$ \\
 & $V$/f.u. & 53.19 \AA$^3$ & $V$/f.u. & 54.37 \AA$^3$ & $V$/f.u. & 54.20 \AA$^3$ \\
 & Ca $4c$ & (0.0367, 1/4, 0.0077) & Ca $4c$ & (0.0427, 1/4, 0.0081) & Ca $4e$ & (0.0415, 0.2501, 0.0087) \\
 & Cr $4b$ & (0, 0, 1/2) & Cr $4b$ & (0, 0, 1/2) & Cr1 $2c$ & (0, 0, 1/2) \\
 &  &  &  &  & Cr2 $2d$ & (0, 1/2, 1/2) \\
 & O1 $4c$ & (0.4904, 1/4, 0.9408) & O1 $4c$ & (0.4791, 1/4, 0.9236) & O1 $4e$ & (0.4836, 0.2499, 0.9278) \\
 & O2 $8d$ & (0.2864, 0.0325, 0.2871) & O2 $8d$ & (0.2939, 0.0392, 0.2842) & O2 $4e$ & (0.2843, 0.0390, 0.2939) \\
 &  &  &  &  & O3 $4e$ & (0.7053, 0.5373, 0.7147) \\
\midrule
\multirow{11}{*}{G-AFM} & $a$ & 5.3441 & $a$ & 5.4470 &  & --- \\
 & $b$ & 7.5110 & $b$ & 7.4952 &  &  \\
 & $c$ & 5.3016 & $c$ & 5.3194 &  &  \\
 & $\alpha,\beta,\gamma$ & 90$^\circ$ & $\alpha,\beta,\gamma$ & 90$^\circ$ &  &  \\
 & $V$/f.u. & 53.20 \AA$^3$ & $V$/f.u. & 54.29 \AA$^3$ &  &  \\
 & Ca $4c$ & (0.0344, 1/4, 0.0059) & Ca $4c$ & (0.0425, 1/4, 0.0074) &  &  \\
 & Cr $4b$ & (0, 0, 1/2) & Cr $4b$ & (0, 0, 1/2) &  &  \\
 &  &  &  &  &  &  \\
 & O1 $4c$ & (0.4897, 1/4, 0.9390) & O1 $4c$ & (0.4834, 1/4, 0.9282) &  &  \\
 & O2 $8d$ & (0.2851, 0.0319, 0.2860) & O2 $8d$ & (0.2956, 0.0378, 0.2846) &  &  \\
 &  &  &  &  &  &  \\
\midrule
\multirow{11}{*}{A-AFM} & $a$ & 5.3347 & $a$ & 5.4424 & $a$ & 5.3984 \\
 & $b$ & 7.5644 & $b$ & 7.5269 & $b$ & 7.5641 \\
 & $c$ & 5.2783 & $c$ & 5.3027 & $c$ & 5.3115 \\
 & $\alpha,\beta,\gamma$ & 90$^\circ$ & $\alpha,\beta,\gamma$ & 90$^\circ$ & $\gamma$ & 90.40$^\circ$ \\
 & $V$/f.u. & 53.25 \AA$^3$ & $V$/f.u. & 54.30 \AA$^3$ & $V$/f.u. & 54.22 \AA$^3$ \\
 & Ca $4c$ & (0.0379, 1/4, 0.0052) & Ca $4c$ & (0.0447, 1/4, 0.0064) & Ca $4e$ & (0.0420, 0.2516, 0.0063) \\
 & Cr $4b$ & (0, 0, 1/2) & Cr $4b$ & (0, 0, 1/2) & Cr1 $2c$ & (0, 0, 1/2) \\
 &  &  &  &  & Cr2 $2d$ & (0, 1/2, 1/2) \\
 & O1 $4c$ & (0.4868, 1/4, 0.9357) & O1 $4c$ & (0.4827, 1/4, 0.9285) & O1 $4e$ & (0.4826, 0.2505, 0.9293) \\
 & O2 $8d$ & (0.2900, 0.0338, 0.2910) & O2 $8d$ & (0.2990, 0.0376, 0.2883) & O2 $4e$ & (0.2877, 0.0383, 0.2958) \\
 &  &  &  &  & O3 $4e$ & (0.7015, 0.5366, 0.7104) \\
\bottomrule
\end{tabular}
\caption{Relaxed PBE+$U$ structures of CaCrO$_3$ (20-atom cells). All cells are given in the $Pnma$ setting ($b$ = long axis, origin at the inversion center, Cr on $4b$); the $P2_1/c$ (G-OO) cells are expressed in the axes and origin of their pseudo-$Pnma$ parent (non-standard setting $P 1 1 2_1/a$, unique axis $c$), so that lattice vectors and coordinates compare directly. Wyckoff letters refer to the standard settings. Lattice lengths in \AA; fractional coordinates $(x, y, z)$. The $Pnma$ $8d$ O site splits into two $4e$ orbits (O2, O3) and the Cr $4b$ site into two orbits (Cr1, Cr2) in $P2_1/c$; O2 and Cr1 contain the $Pnma$ representative, O3 and Cr2 are listed at the corresponding $Pnma$-equivalent position. The G-OO phase is not considered for G-AFM.}
\end{table}
\clearpage

\section{Distortion mode amplitudes evolution}
\begin{figure}[H]
    \centering
    \includegraphics[width=1\linewidth]{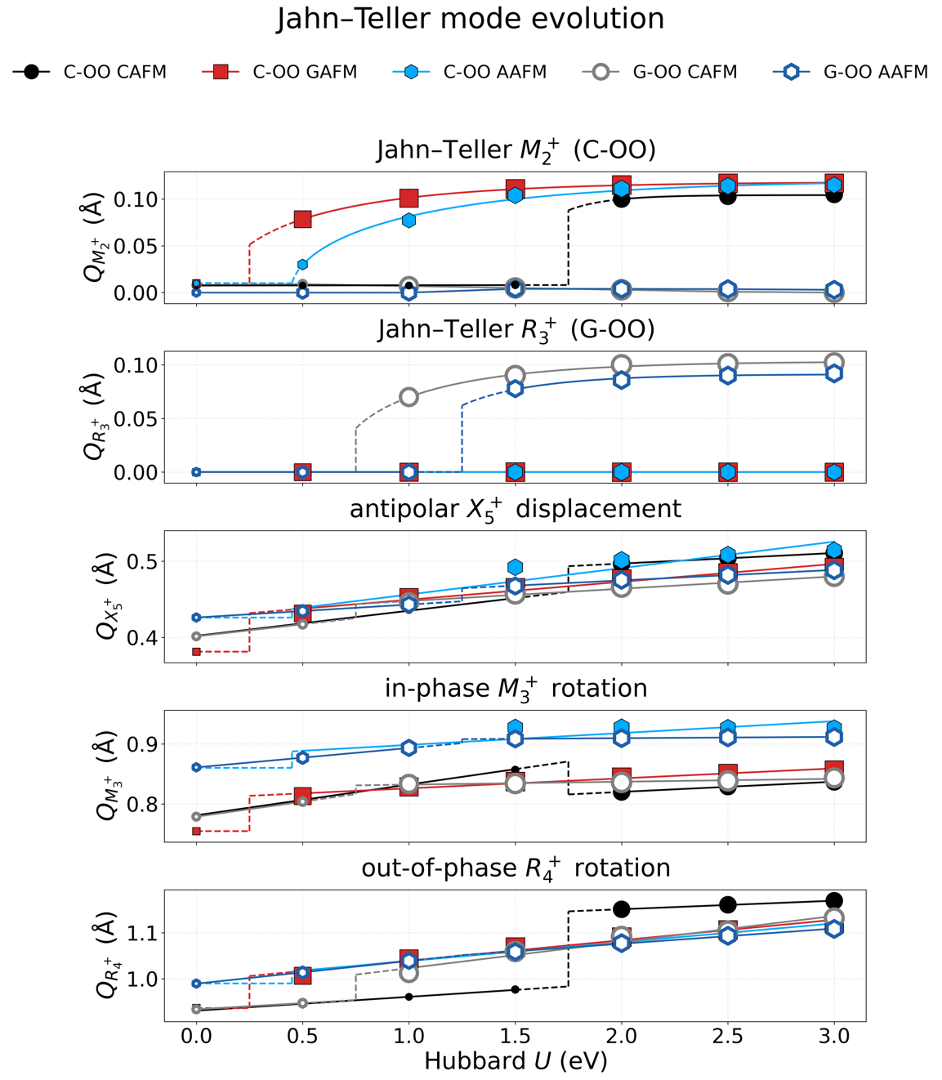}
    \caption{Evolution of all the possible distortion modes, present in \ce{CaCrO3}, wit U. Both the Jahn-Teller (M$_2^+$ and R$_3^+$) and the intrinsic distortion modes that forms the $Pnma$ symmetry (X$_5^+$, M$_3^+$ and R$_4^+$).}
    \label{fig:placeholder}
\end{figure}

\section{Effective crystal-field splitting}
\begin{figure}[H]
    \centering
    \includegraphics[width=1\linewidth]{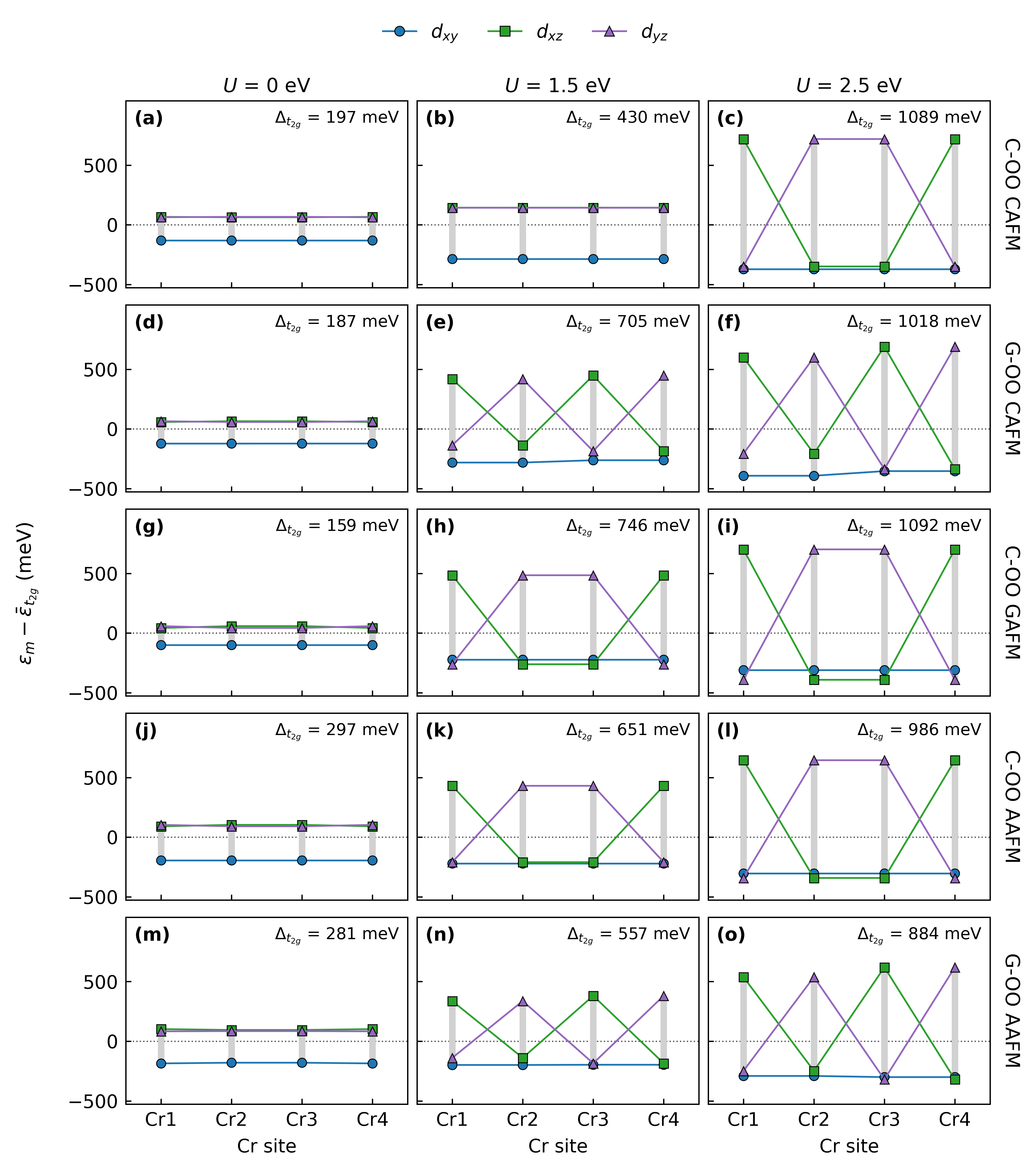}
    \caption{Crystal field splitting energies of the $t_{2g}$ orbitals for different $U$ values ($U=0,1.5,2.5$~eV) and the five different phases. The dxy orbital (denoted by the blue color) is always occupied through the evolution of U. At $U=0$~eV, $d_{xz}$ (green) and $d_{yz}$ (purple) are both degenerate in energy. The onset of either G-OO or C-OO breaks the degeneracy between $d_{xz}$ and $d_{yz}$ in two different patterns. All phases, but C-OO C-AFM, are already OO at $U=1.5$~eV. C-OO pattern in C-AFM is observed later and here shown in the $U=2.5$~eV column.   }
    \label{fig:crystal_field}
\end{figure}

\section{Strain Calculations}
\subsection{Relative stability of the phases}
\begin{figure}[H]
    \centering
    \includegraphics[width=1\linewidth]{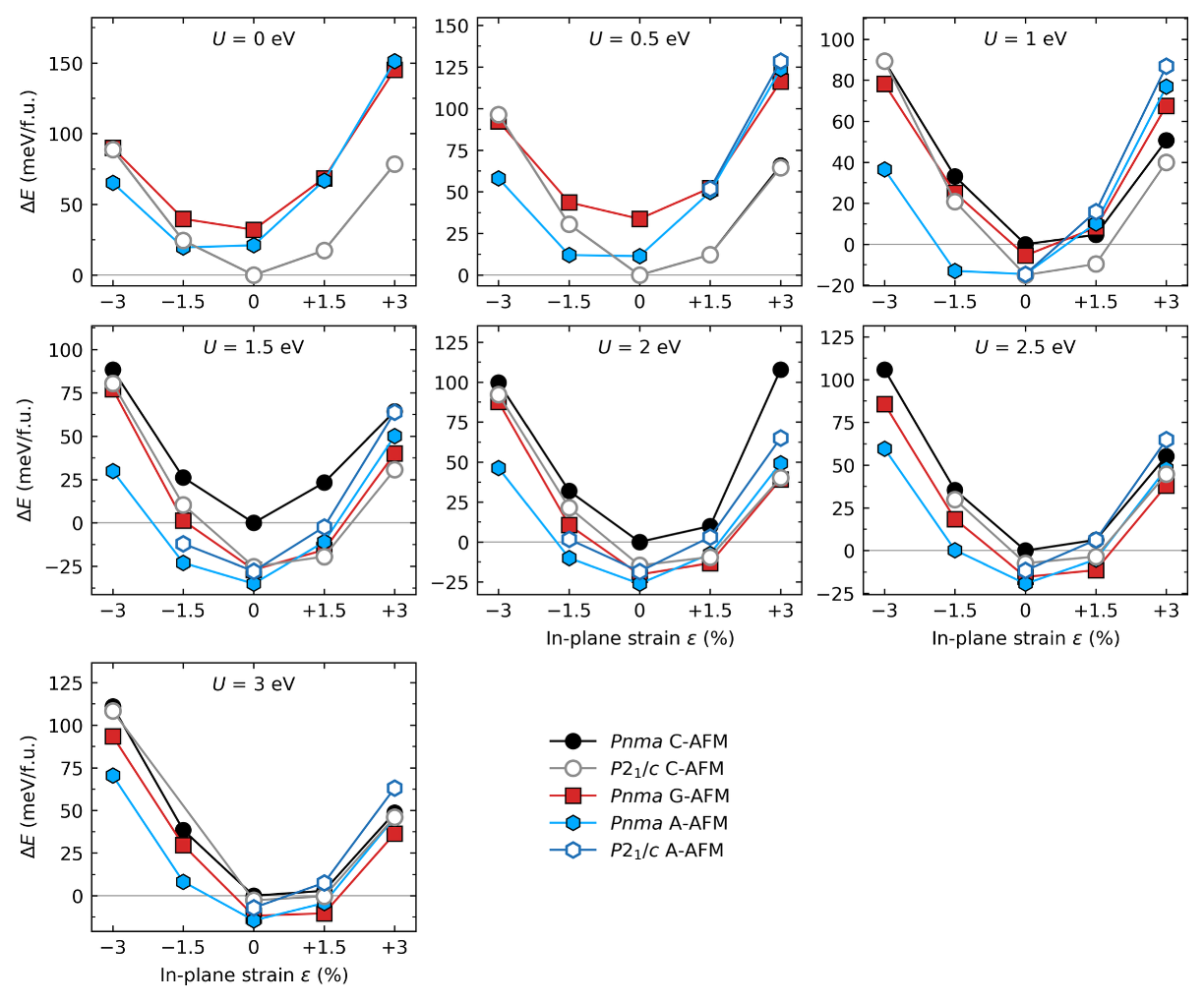}
    \caption{The different plots show for U values ,that go from 0 to 3 eV, the relative stability under strain of the different studied phases. The reference zero is established for Pnma CAFM (C-OO when orbitally ordered). These plots help to construct the phase diagram shown in Fig. 4 of the manuscript. }
    \label{fig:epitaxial_strain_energies}
\end{figure}
\clearpage

\begin{figure}[H]
    \centering
    \includegraphics[width=1\linewidth]{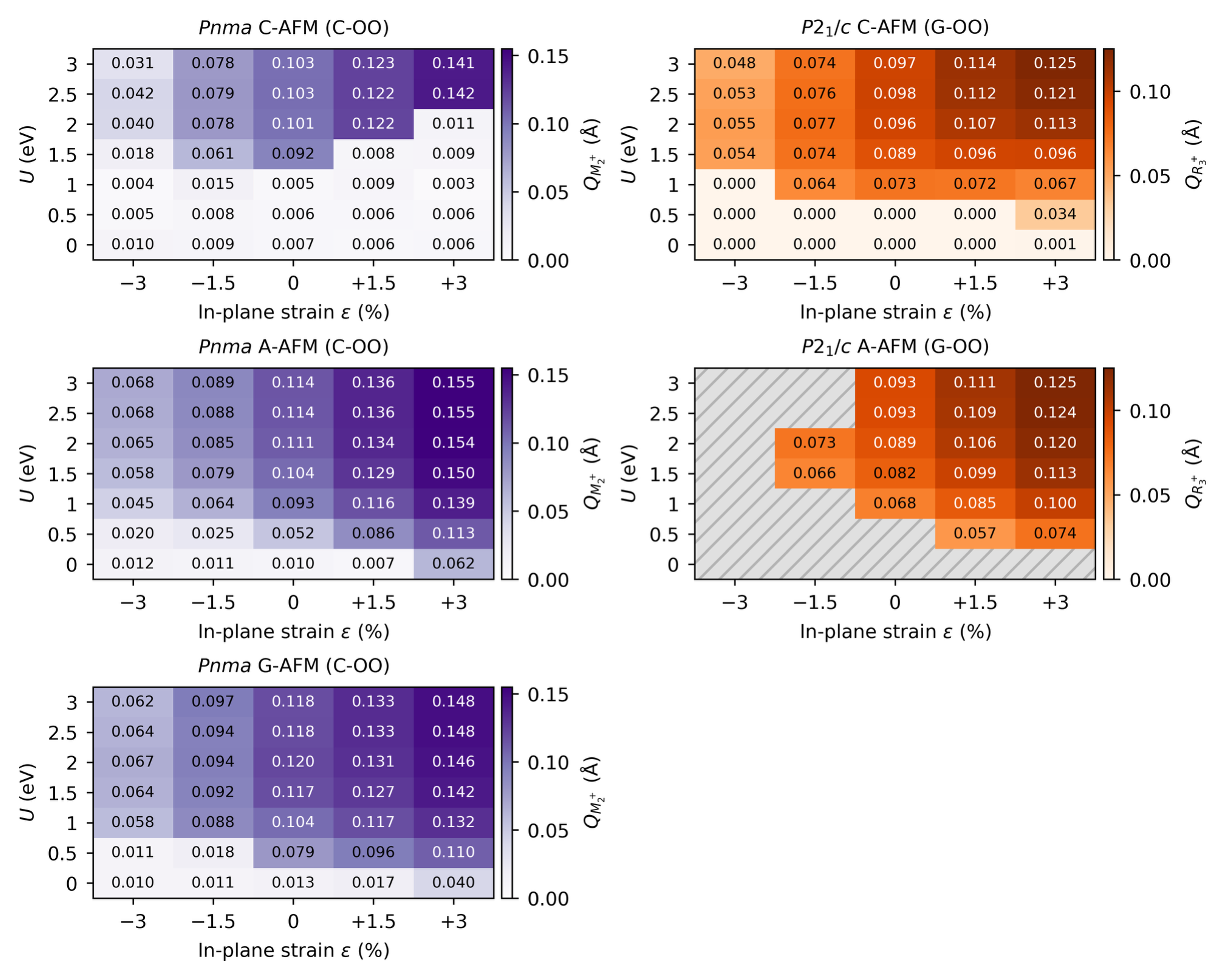}
    \caption{The different color maps show $M2+$ (left column) and $R3+$ (right column) Jahn-Teller amplitudes, related to respective C- and G-type of Orbital ordering, for the different studied phases. It is shown how, under epitaxial strain, significant amplitudes for Jahn-Teller distortions are obtained for lower $U$ values calculations, indicating a pathway to orbital ordering through epitaxial strain. It is noted, that for the G-OO/A-AFM, the grey hatched areas represent calculations that have converged towards $Pnma$ (C-OO) A-AFM. Both this and figure~\ref{fig:epitaxial_strain_energies} are combined in order to construct the phase diagram shown in Fig.~4 of the manuscript. }
    \label{fig:epitaxial_strain_OO}
\end{figure}
\clearpage

\section{Symmetry considerations for altermagnetic splitting}
\subsection{\texorpdfstring{$Pnma$}{Pnma} symmetry and spin-space groups}
 
We analyze the non-relativistic spin splitting within the spin-space-group formalism [without spin-orbit coupling (SOC)], where spin rotations and real-space operations act independently. The crystal belongs to space group No.~62 in the standard $Pnma$ setting, with $b$ the long axis; $x$, $y$ and $z$ denote the directions parallel to $a$, $b$ and $c$, respectively (in reciprocal space as well, since the lattice is orthorhombic). The four Cr atoms occupy the $4b$ Wyckoff positions
\begin{equation}
\mathrm{Cr}_1=\left(\tfrac12,0,0\right),\quad
\mathrm{Cr}_2=\left(0,0,\tfrac12\right),\quad
\mathrm{Cr}_3=\left(0,\tfrac12,\tfrac12\right),\quad
\mathrm{Cr}_4=\left(\tfrac12,\tfrac12,0\right),
\end{equation}
all of which are inversion centers. The relevant operations are the $n$-glide, the mirror and the $a$-glide,
\begin{equation}
g_x=\left\{m_x\middle|\tfrac12\,\tfrac12\,\tfrac12\right\},\qquad
g_y=\left\{m_y\middle|0\,\tfrac12\,0\right\},\qquad
g_z=\left\{m_z\middle|\tfrac12\,0\,\tfrac12\right\},
\label{eq:symm_op}
\end{equation}
whose point parts $m_i$ reverse the $i$-th coordinate, $k_i\rightarrow-k_i$, and which permute the Cr sites as
\begin{equation}
g_x:(1;3)(2;4),\qquad g_y:(1;4)(2;3),\qquad g_z:(1;2)(3;4).
\end{equation}
Note that $g_y$ is a true mirror located at $y=\tfrac14$, whereas $g_x$ and $g_z$ are intrinsically nonsymmorphic glides.
 
In a collinear magnet, a spin-space-group operation $[S\|g]$ pairs a spin operation $S$ with a spatial operation $g$. Operations $[E\|g]$ map each spin sublattice onto itself, while $[C_2^\perp\|g]$, with $C_2^\perp$, introduces a $180^\circ$ spin rotation about an axis perpendicular to the moments.  

We can define $\Delta(\mathbf k)=E_\uparrow(\mathbf k)-E_\downarrow(\mathbf k)$,
\begin{equation}
[E\|g]:\ \Delta(g\mathbf k)=+\Delta(\mathbf k),\qquad
[C_2^\perp\|g]:\ \Delta(g\mathbf k)=-\Delta(\mathbf k).
\label{eq:spin-rules}
\end{equation}

The splitting has even parity (no $p$-wave terms), and any plane left invariant by a spin-exchanging operation is a symmetry-protected nodal plane, $\Delta=0$. Near $\Gamma$ the invariant planes of $g_x$, $g_y$, $g_z$ are $k_x=0$, $k_y=0$ and $k_z=0$; which of them are nodal depends only on the magnetic order.
 
We consider the, equivalent to these planes, diagonal paths $\Gamma$--$S$ $(q,q,0)$, $\Gamma$--$U$ $(q,0,q)$ and $\Gamma$--$T$ $(0,q,q)$, with $S=(\tfrac12,\tfrac12,0)$, $U=(\tfrac12,0,\tfrac12)$ and $T=(0,\tfrac12,\tfrac12)$ in reciprocal-lattice units.
 
\subsubsection{C-type antiferromagnetic order}
We label the sublattice moments by $m_i=\pm1$ along the collinear axis. For C-AFM (antiferromagnetic within the $ac$ planes, ferromagnetic along $b$),
\begin{equation}
(m_1,m_2,m_3,m_4)=(+,-,-,+).
\end{equation}
$g_x$ $(1\leftrightarrow3)$ and $g_z$ $(1\leftrightarrow2)$ connect opposite moments, whereas $g_y$ $(1\leftrightarrow4)$ connects equal ones. The spin group therefore contains
\begin{equation}
[C_2^\perp\|g_x],\qquad [E\|g_y],\qquad [C_2^\perp\|g_z],
\end{equation}
with spin-preserving subgroup $H_C=C_{2h}^{(y)}=\{E,\bar1,2_y,m_y\}$. From Eq.~\eqref{eq:spin-rules}, $\Delta_C$ is odd in $k_x$ and in $k_z$ and even in $k_y$, so $k_x=0$ and $k_z=0$ are nodal planes and the lowest-order form factor is
\begin{equation}
\Delta_C(\mathbf k)\simeq\alpha_C\,k_xk_z,
\end{equation}
a $d_{xz}$-like texture (referring to the momentum dependence of the splitting, not to orbital character). Along the three paths:
\begin{equation}
\Delta_C^{\Gamma\text{--}S}=0,\qquad
\Delta_C^{\Gamma\text{--}U}\simeq\alpha_C q^2,\qquad
\Delta_C^{\Gamma\text{--}T}=0,
\end{equation}
so only $\Gamma$--$U$ is allowed to split.
 
\subsubsection{G- and A-type antiferromagnetic order}
The same reasoning applies to the other two orders. For G-AFM, $(m_1,m_2,m_3,m_4)=(+,-,+,-)$: $g_x$ preserves the sublattices while $g_y$ and $g_z$ exchange them, giving $H_G=C_{2h}^{(x)}$, nodal planes $k_y=0$ and $k_z=0$, and $\Delta_G\simeq\alpha_G\,k_yk_z$ ($d_{yz}$), so splitting is allowed only along $\Gamma$--$T$. For A-AFM (ferromagnetic $ac$ planes stacked antiferromagnetically along $b$), $(m_1,m_2,m_3,m_4)=(+,+,-,-)$: $g_z$ preserves the sublattices while $g_x$ and $g_y$ exchange them, giving $H_A=C_{2h}^{(z)}$, nodal planes $k_x=0$ and $k_y=0$, and $\Delta_A\simeq\alpha_A\,k_xk_y$ ($d_{xy}$), so splitting is allowed only along $\Gamma$--$S$.
 
\subsubsection{Summary}
The three orders leave the $Pnma$ crystal symmetry unchanged; they only select which index-two subgroup $H\subset D_{2h}$ preserves the spin sublattices, thereby rotating the $d$-wave form factor among the three orthogonal planes (Table~\ref{tab:altermagnet}).
 
\begin{table}[H]
\centering
\caption{Spin-space-group classification of the C-, G- and A-type orders in $Pnma$. The columns $g_x$, $g_y$, $g_z$ give the spin part paired with each operation.}
\label{tab:altermagnet}
\begin{tabular}{c|c|ccc|c|c|c|c}
Order & $(m_1,m_2,m_3,m_4)$ & $g_x$ & $g_y$ & $g_z$ & $H$ & Form factor & Nodal planes & Split path\\
\hline
C-AFM & $(+,-,-,+)$ & $C_2^\perp$ & $E$ & $C_2^\perp$ & $C_{2h}^{(y)}$ & $k_xk_z$ ($d_{xz}$) & $k_x=0,\ k_z=0$ & $\Gamma$--$U$\\
G-AFM & $(+,-,+,-)$ & $E$ & $C_2^\perp$ & $C_2^\perp$ & $C_{2h}^{(x)}$ & $k_yk_z$ ($d_{yz}$) & $k_y=0,\ k_z=0$ & $\Gamma$--$T$\\
A-AFM & $(+,+,-,-)$ & $C_2^\perp$ & $C_2^\perp$ & $E$ & $C_{2h}^{(z)}$ & $k_xk_y$ ($d_{xy}$) & $k_x=0,\ k_y=0$ & $\Gamma$--$S$
\end{tabular}
\end{table}
 
The analysis holds for generic points inside the paths in the non-relativistic collinear limit. At $\Gamma$ all form factors vanish; at the zone-boundary points $S$, $U$ and $T$ additional degeneracies may arise from the nonsymmorphic translations. In $Pnma$ symmetry, C-OO can develop without any necessary symmetry breaking transformation. The effect of it is seen in the increase of amplitude of the corresponding magnetic octupoles, which have the same shape as the form factors showed in figure~\ref{fig:altermagnetic_lobes}:
 
\begin{figure}[H]
\centering
\includegraphics[width=0.99\linewidth]{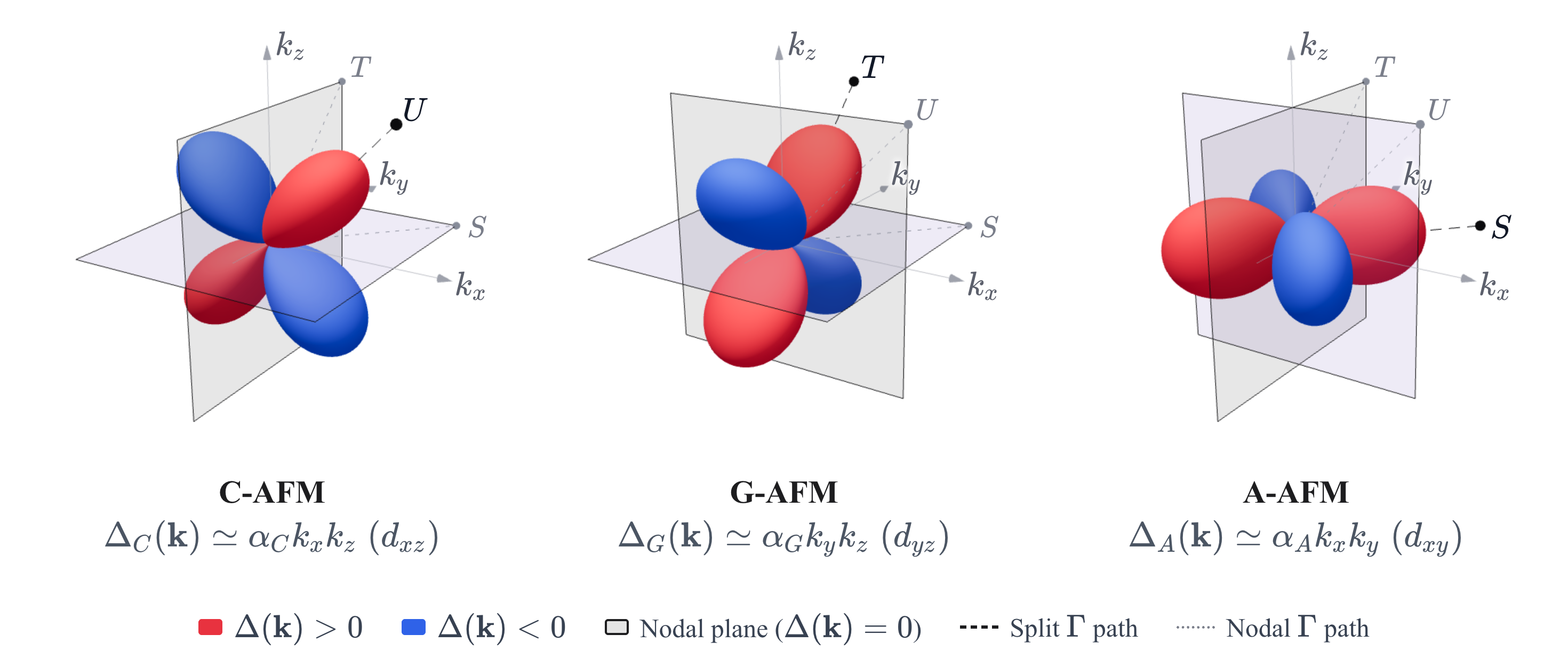}
\caption{Momentum-space form factors of the non-relativistic spin splitting for the C-, G- and A-type orders in the $Pnma$ setting.}
\label{fig:altermagnetic_lobes}
\end{figure}
\subsection{\texorpdfstring{$P2_1/c$}{P21/c} symmetry and spin-space groups}

The onset of G-type orbital ordering, $(\tau_1,\tau_2,\tau_3,\tau_4)=(+,-,+,-)$, is incompatible with part of the $Pnma$ symmetry. The orbital-exchanging $n$-glide $g_x$ $(1;3)(2;4)$ would connect sites with the same orbital, and the orbital-preserving mirror $g_y$ $(1;4)(2;3)$ would connect sites with different orbitals, so both are lost. Only the $a$-glide $g_z$, the corresponding screw axis and inversion survive,
\begin{equation}
g_z=\left\{m_z\middle|\tfrac12\,0\,\tfrac12\right\},\qquad
s_z=\bar1\,g_z=\left\{2_z\middle|\tfrac12\,0\,\tfrac12\right\},\qquad
\bar1,
\label{eq:symm_op_P21c}
\end{equation}
which form the monoclinic space group $P2_1/c$ (No.~14) with point group $C_{2h}^{(z)}$ and unique axis $c$ ($P112_1/a$ setting). This symmetry lowering is accompanied by the $R_3^+$ Jahn--Teller mode. To allow a direct comparison with $Pnma$, we keep the parent orthorhombic cell, the axes $x\parallel a$, $y\parallel b$, $z\parallel c$, the Cr labels and the path labels $S$, $U$ and $T$ of the previous section.

Both $g_z$ and $s_z$ permute the Cr sites as $(1;2)(3;4)$, while inversion leaves each site invariant. The Cr atoms therefore split into two crystallographically inequivalent pairs, the $ac$ layers $L_1=\{\mathrm{Cr}_1,\mathrm{Cr}_2\}$ at $y=0$ and $L_2=\{\mathrm{Cr}_3,\mathrm{Cr}_4\}$ at $y=\tfrac12$, which are no longer related by any symmetry. The rules of Eq.~\eqref{eq:spin-rules} still apply, but with only one mirror-type operation left, $k_z=0$ is the only plane that can become a symmetry-protected nodal plane; whether it does depends on the spin part paired with $g_z$.

\subsubsection{C-type antiferromagnetic order}
For C-AFM, $(m_1,m_2,m_3,m_4)=(+,-,-,+)$, so $g_z$ and $s_z$ connect opposite moments within each layer, while inversion preserves them. The spin group contains
\begin{equation}
[E\|\bar1],\qquad [C_2^\perp\|g_z],\qquad [C_2^\perp\|s_z],
\end{equation}
with spin-preserving subgroup $H_C=C_i=\{E,\bar1\}$. From Eq.~\eqref{eq:spin-rules}, $\Delta_C$ is even in $\mathbf k$, odd in $k_z$ and odd under $(k_x,k_y)\rightarrow(-k_x,-k_y)$, so the lowest-order form factor is
\begin{equation}
\Delta_C(\mathbf k)\simeq k_z\left(\alpha_C\,k_x+\beta_C\,k_y\right),
\end{equation}
a mixture of $d_{xz}$- and $d_{yz}$-like components. The system remains a $d$-wave altermagnet, but of monoclinic type: only $k_z=0$ is a symmetry-protected nodal plane, while the second zero, $\alpha_Ck_x+\beta_Ck_y=0$, is not pinned by symmetry and rotates about $k_z$ with the ratio $\beta_C/\alpha_C$. Along the three paths,
\begin{equation}
\Delta_C^{\Gamma\text{--}S}=0,\qquad
\Delta_C^{\Gamma\text{--}U}\simeq\alpha_C q^2,\qquad
\Delta_C^{\Gamma\text{--}T}\simeq\beta_C q^2,
\end{equation}
so, in addition to $\Gamma$--$U$, the $\Gamma$--$T$ path becomes allowed to split. The new coefficient $\beta_C$ originates from the inequivalence of $L_1$ and $L_2$ and vanishes in the $Pnma$ limit ($R_3^+\rightarrow0$), where the pure $d_{xz}$ form factor is recovered.
\begin{figure}[H]
\centering
\includegraphics[width=0.99\linewidth]{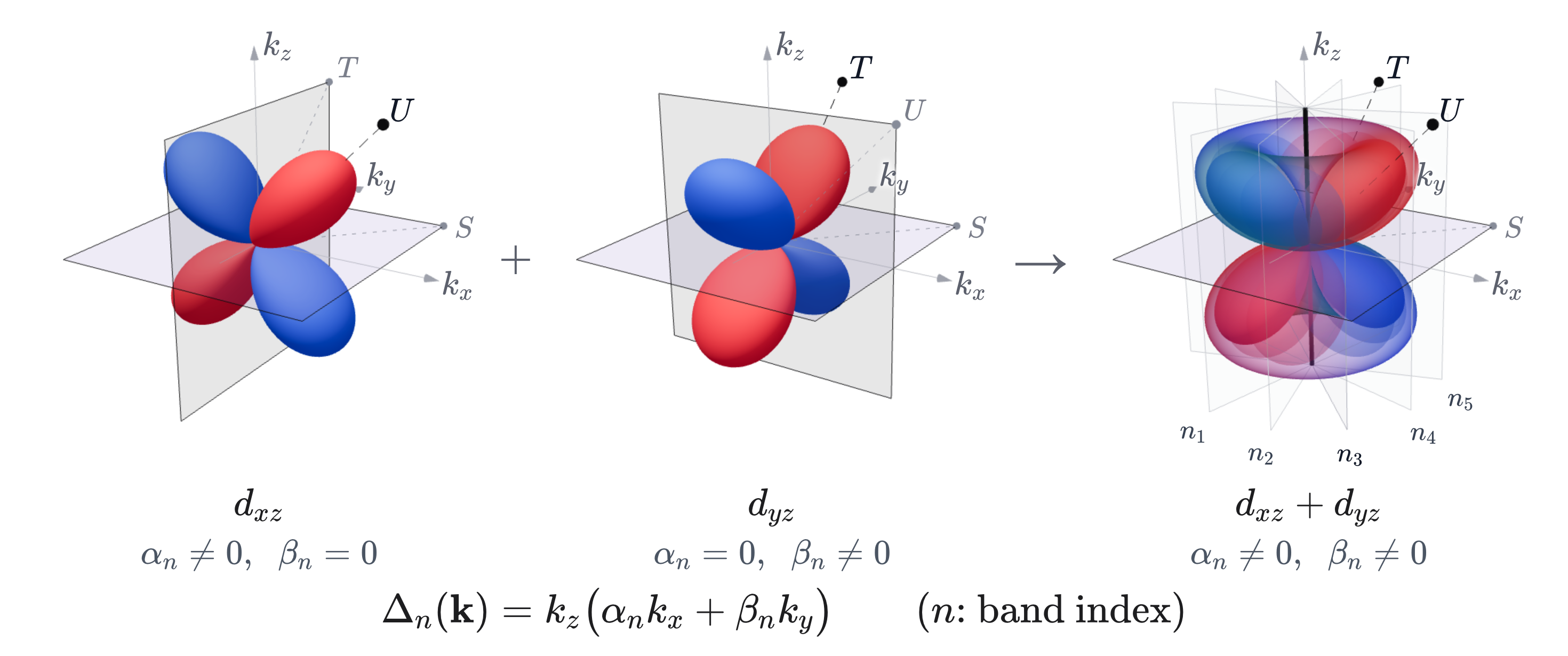}
\caption{Momentum-space form factors of the non-relativistic spin splitting for the C-AFM order in the $P2_1/c$ phase, in the axes of the parent $Pnma$ cell.}
\label{fig:P21c_lobes}
\end{figure}
\subsubsection{A-type antiferromagnetic order}
For A-AFM, $(m_1,m_2,m_3,m_4)=(+,+,-,-)$, so $g_z$ and $s_z$ connect equal moments, and all operations of $P2_1/c$ enter with the identity in spin space,
\begin{equation}
[E\|\bar1],\qquad [E\|g_z],\qquad [E\|s_z],
\end{equation}
with $H_A=C_{2h}^{(z)}$. No operation exchanges the spin sublattices, which now coincide with the inequivalent layers $L_1$ (spin up) and $L_2$ (spin down). The splitting is only required to be even in $k_z$ and under $(k_x,k_y)\rightarrow(-k_x,-k_y)$, so to lowest order
\begin{equation}
\Delta_A(\mathbf k)\simeq\Delta_0+\alpha_A\,k_xk_y+\textstyle\sum_i c_i\,k_i^2,
\end{equation}
where the $k_xk_z$ and $k_yk_z$ terms are forbidden by $[E\|g_z]$. The splitting is finite already at $\Gamma$ and there are no nodal planes, so all three paths are split:
\begin{equation}
\begin{aligned}
\Delta_A^{\Gamma\text{--}S}&\simeq\Delta_0+(\alpha_A+c_x+c_y)\,q^2,\\
\Delta_A^{\Gamma\text{--}U}&\simeq\Delta_0+(c_x+c_z)\,q^2,\\
\Delta_A^{\Gamma\text{--}T}&\simeq\Delta_0+(c_y+c_z)\,q^2 .
\end{aligned}
\end{equation}
This phase is therefore not an altermagnet but a fully compensated ferrimagnet, in which the vanishing net moment results from the electron count rather than from symmetry. The terms $\Delta_0$ and $c_i$ vanish in the $Pnma$ limit, where the $d_{xy}$ altermagnet is recovered.

\subsubsection{Summary}
G-type orbital ordering removes $g_x$ and $g_y$, leaving $g_z$ as the only operation that can pin a nodal plane. The two magnetic orders differ in whether this operation is: spin-exchanging (C-AFM), so the system remains a $d$-wave altermagnet with a mixed, rotated form factor. Or spin-preserving (A-AFM), in which case all spin-exchanging operations are lost and the splitting extends to $\Gamma$ (Table~\ref{tab:P21c}).

\begin{table}[H]
\centering
\caption{Spin-space-group classification of the C- and A-type orders in the $P2_1/c$ phase with G-type orbital ordering, in the axes of the parent $Pnma$ cell. The columns $\bar1$ and $g_z,s_z$ give the spin part paired with each operation.}
\label{tab:P21c}

\begin{tabular}{c|c|cc|c|c|c|c}
Order & $(m_1,m_2,m_3,m_4)$ & $\bar1$ & $g_z,\,s_z$ & $H$ & Form factor & Nodal planes & Split paths\\
\hline
C-AFM & $(+,-,-,+)$ & $E$ & $C_2^\perp$ & $C_i$ & $k_z(\alpha k_x+\beta k_y)$ ($d_{xz}+d_{yz}$) & $k_z=0$ & $\Gamma$--$U$, $\Gamma$--$T$\\
A-AFM & $(+,+,-,-)$ & $E$ & $E$ & $C_{2h}^{(z)}$ & $\Delta_0+\alpha k_xk_y+\dots$ & none & all, including $\Gamma$
\end{tabular}
\end{table}
\clearpage

\section{Multipoles details}
The spin-density multipole components $\mathcal{O}_{d}$ ($d = xy, yz, z^2, xz, x^2-y^2$) are the $l=2$ components of the spin density $m_z(\mathbf r)=\rho_\uparrow(\mathbf r)-\rho_\downarrow(\mathbf r)$, evaluated within a sphere of radius $R=2$~bohr around each Cr atom. They are obtained from the traceless part of the tensor
\begin{equation}
    \mathcal{O}_{ij}=\int_{|\mathbf r|<R} r_i r_j\, m_z(\mathbf r)\,d^3r,
\end{equation}
whose five independent components correspond to the five $d$ labels above.
With $x \parallel a$, $y \parallel b$ (stacking axis of the Cr layers) and $z \parallel c$. Cr$_1$ (spin-up reference) and Cr$_2$ form layer L1, and Cr$_3$ and Cr$_4$ the layer L2, stacked on Cr$_1$ and Cr$_2$, respectively. The net ferroic octupole is the sum over the four Cr, $F = \mathcal{O}_1 + \mathcal{O}_2 + \mathcal{O}_3 + \mathcal{O}_4$, while the net antiferroic octupoles are the subtractions $A = (\mathcal{O}_1 + \mathcal{O}_2) - (\mathcal{O}_3 + \mathcal{O}_4)$, $C = (\mathcal{O}_1 + \mathcal{O}_3) - (\mathcal{O}_2 + \mathcal{O}_4)$ and $G = (\mathcal{O}_1 + \mathcal{O}_4) - (\mathcal{O}_2 + \mathcal{O}_3)$.
All of the calculated magnetic octupoles values represented below are obtained from symmetrized spin densities.

\begin{figure}[H]
    \centering
    \includegraphics[width=0.99\linewidth]{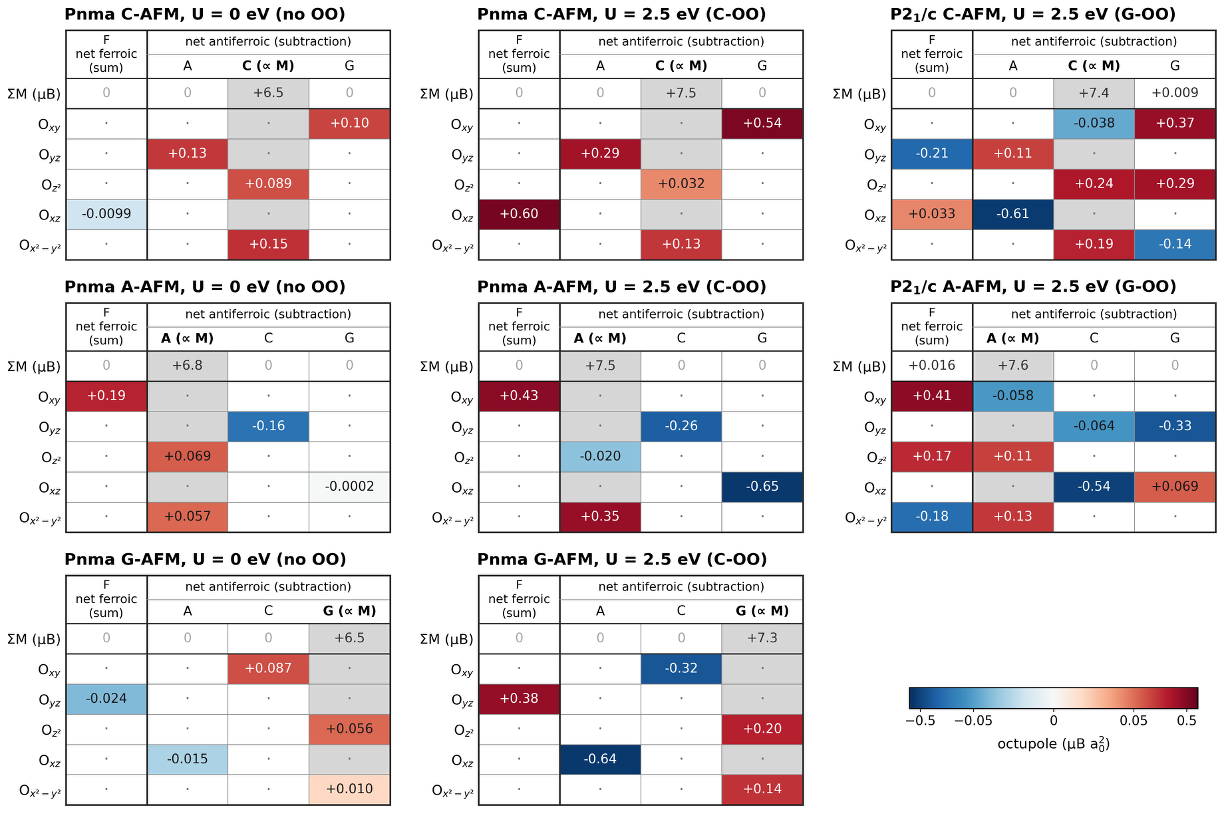}
    \caption{Ferroic and antiferroic magnetic octupoles of the Cr sites in CaCrO$_3$. Rows correspond to the C-AFM, A-AFM and G-AFM magnetic orders; columns to the $Pnma$ structure without orbital order ($U = 0$~eV), the $Pnma$ structure with C-type orbital order (C-OO, $U = 2.5$~eV) and the $P2_1/c$ structure with G-type orbital order (G-OO, $U = 2.5$~eV). The row $\Sigma M$ gives the same combinations of the Cr magnetic moments (in $\mu_B$). The shaded column ($\propto M$) marks the pattern of the magnetic order, and dots denote components forbidden by symmetry.
     }
    \label{fig:octupoles_all_phases}
\end{figure}
\clearpage

\section{Altermagnetic Band Structures}

\subsection{Pnma C-AFM}

\begin{figure}[H]
    \centering
    \includegraphics[width=1\linewidth]{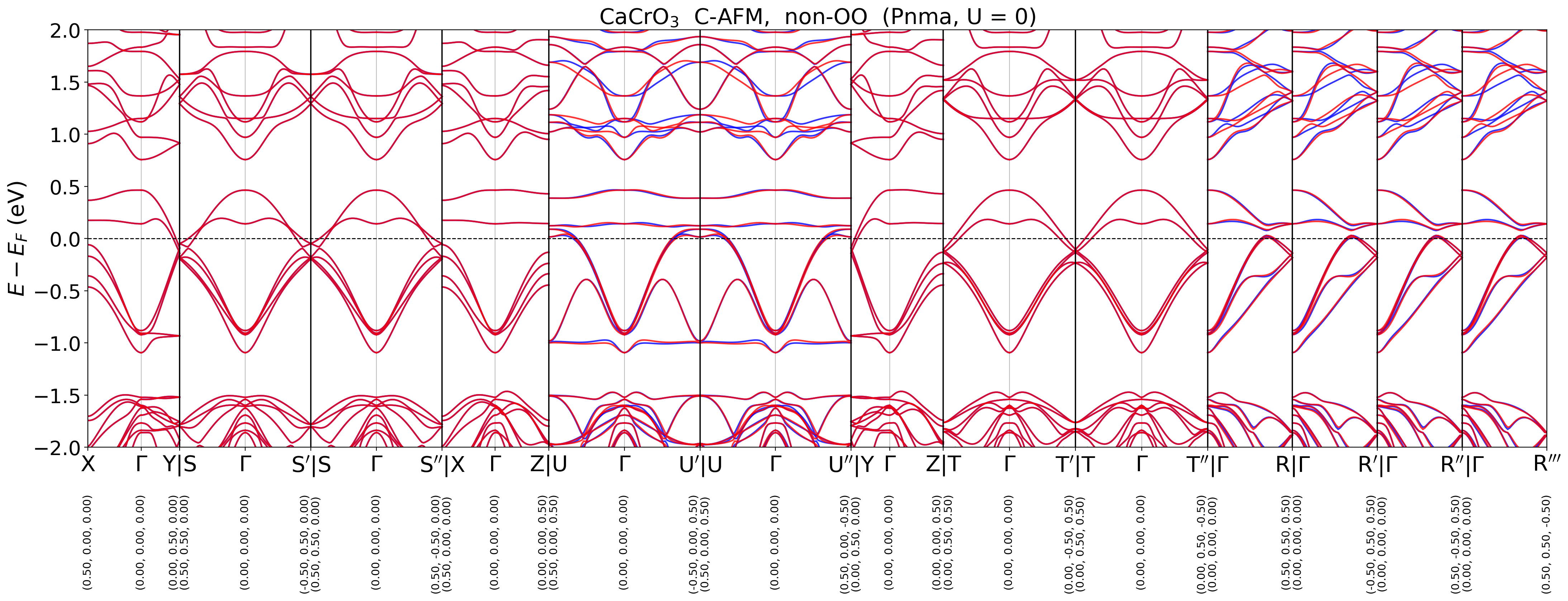}
    \caption{Spin-resolved band structure of the (Pnma) C-AFM phase at U=0. The symmetry of the magnetic state gives a leading altermagnetic spin-splitting term ($\Delta(\mathbf{k})\propto k_xk_z$). Consequently, spin splitting is allowed along ($\Gamma-U$=(q,0,q)), while the ($\Gamma-S$ and $\Gamma-T$) directions are symmetry constrained in the conventional altermagnetic channel.}
    \label{fig:SI_Pnma_CAFM_nonOO}
\end{figure}
\begin{figure}[H]
    \centering
    \includegraphics[width=1\linewidth]{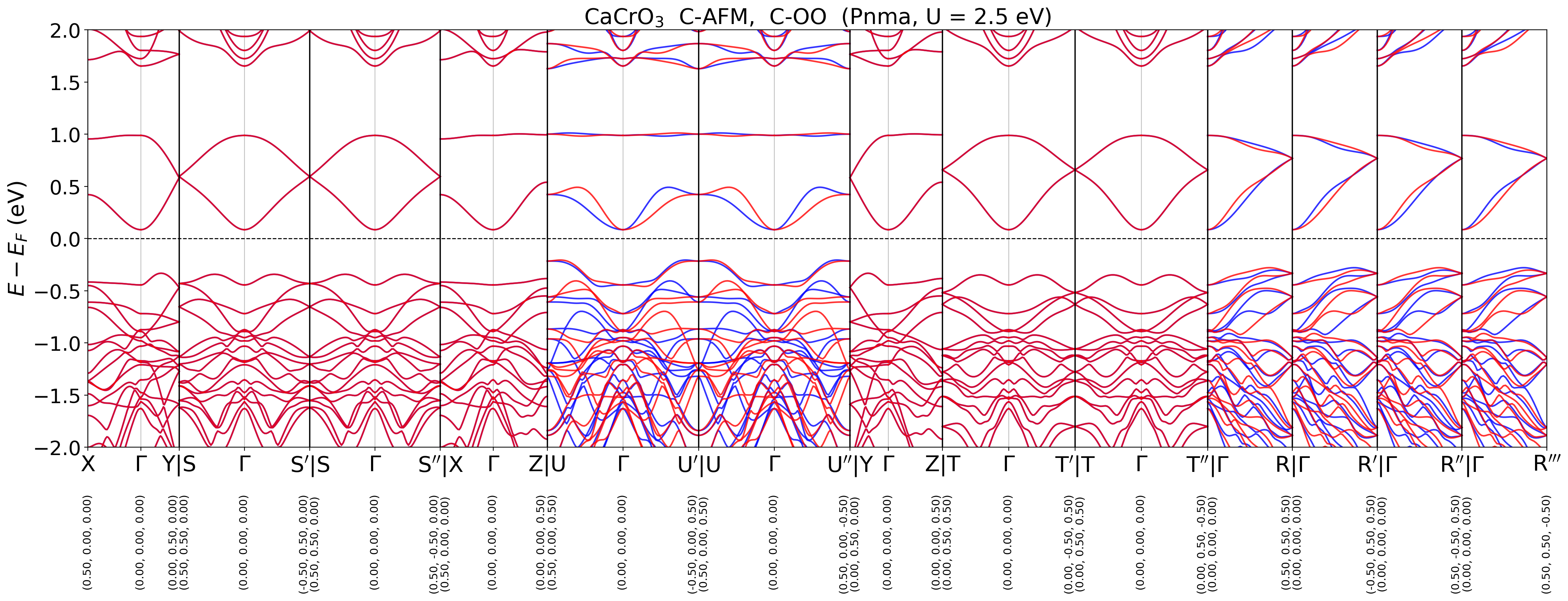}
    \caption{Spin-resolved band structure after orbital ordering (U=2.5). The characteristic altermagnetic splitting remains visible along the symmetry-allowed ($\Gamma-U$) direction, while its magnitude is amplified by the orbital ordering.}
    \label{fig:SI_Pnma_CAFM_COO}
\end{figure}
\clearpage

\subsection{Pnma G-AFM}
\begin{figure}[H]
    \centering
    \includegraphics[width=1\linewidth]{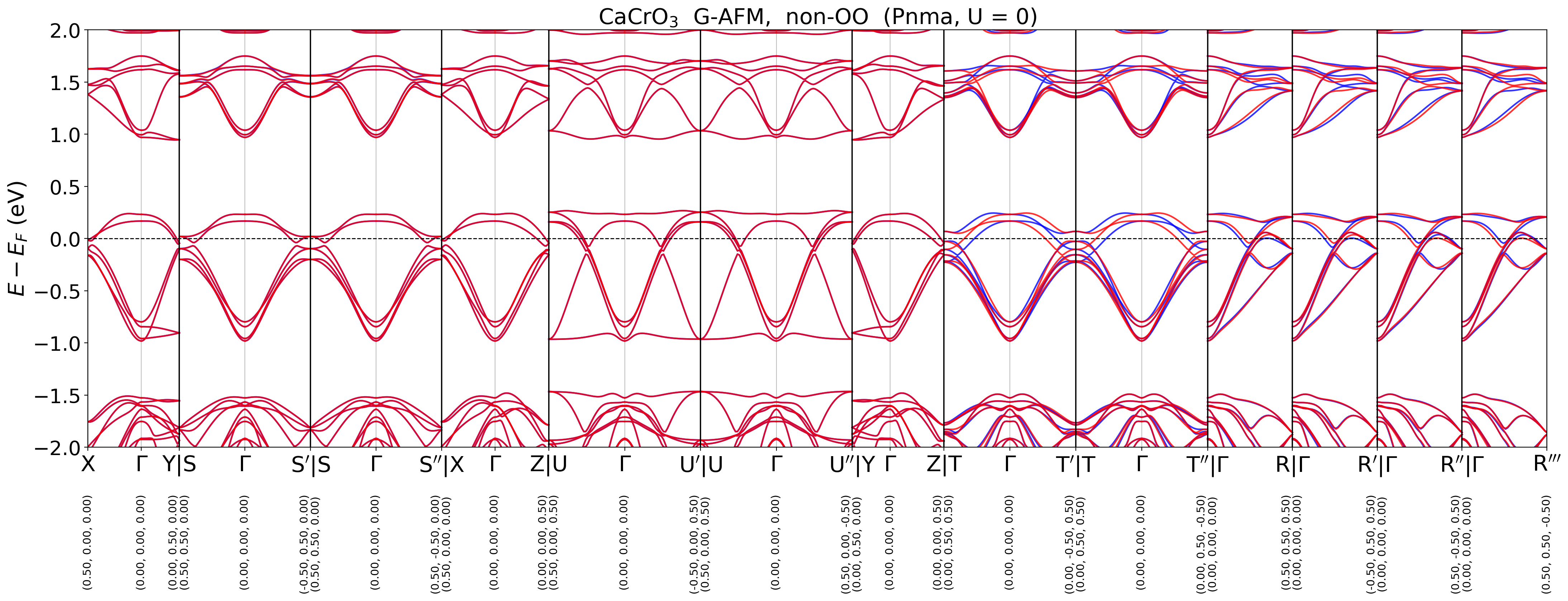}
    \caption{Spin-resolved band structure of the (Pnma) G-AFM phase at U=0. The leading symmetry-allowed altermagnetic term is ($\Delta(\mathbf{k})\propto k_yk_z$), giving a finite spin splitting along ($\Gamma-T=(0,q,q)$). The $\Gamma-U$ and $\Gamma-S$ direction belongs to a symmetry-enforced nodal manifold.}
    \label{fig:SI_Pnma_GAFM_nonOO}
\end{figure}
\begin{figure}[H]
    \centering
    \includegraphics[width=1\linewidth]{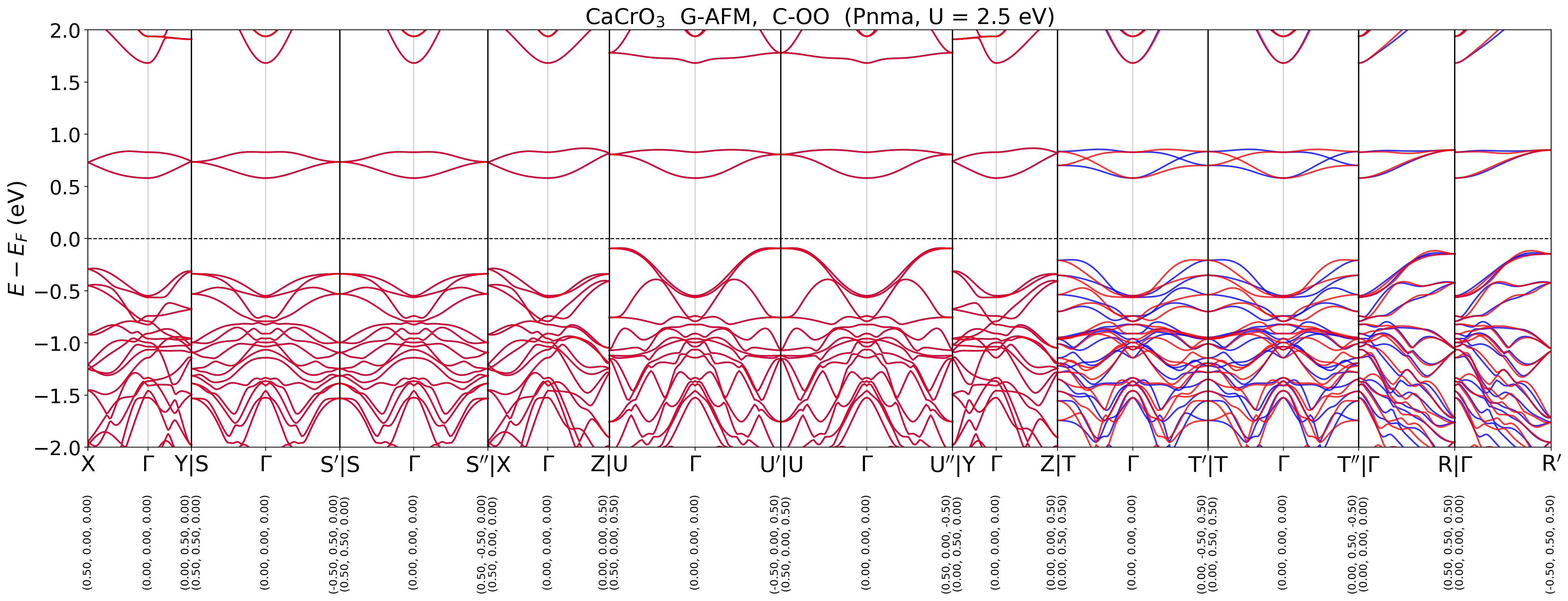}
    \caption{Spin-resolved band structure in the orbitally ordered phase (U=2.5). The $\Gamma-T$ path retains the characteristic ($k_yk_z$) altermagnetic splitting, while orbital ordering modifies its amplitude.}
    \label{fig:SI_Pnma_GAFM_COO}
\end{figure}
\clearpage
\begin{figure}[H]
    \centering
    \includegraphics[width=1\linewidth]{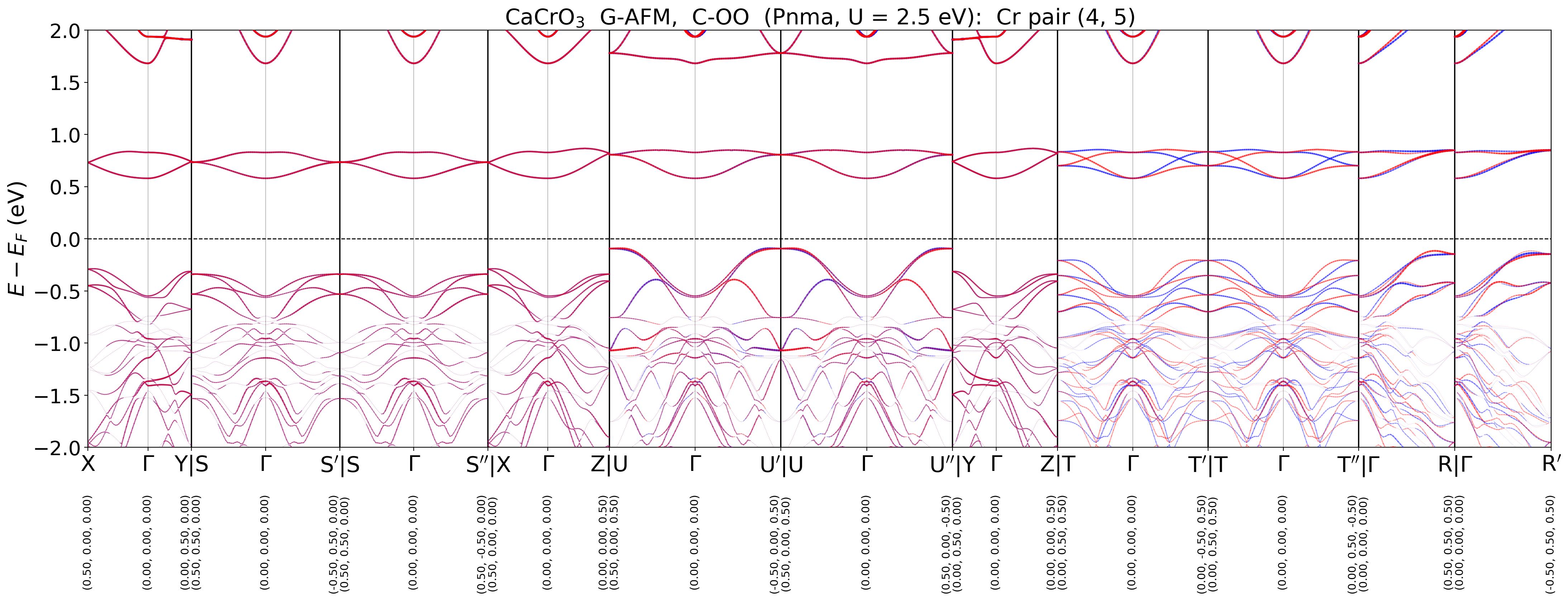}
    \caption{Band structure along the additional anti-altermagnetic ($\Gamma-U$) path at U=2.5. The projection onto Cr atoms 1 and 2 shows the compensated atom-resolved character of the bands along this direction, despite the absence of a net conventional spin splitting. Showing Antialtermagnetism texture for this path.}
    \label{fig:SI_Pnma_GAFM_COO_proj}
\end{figure}

\subsection{Pnma A-AFM}
\begin{figure}[H]
    \centering
    \includegraphics[width=1\linewidth]{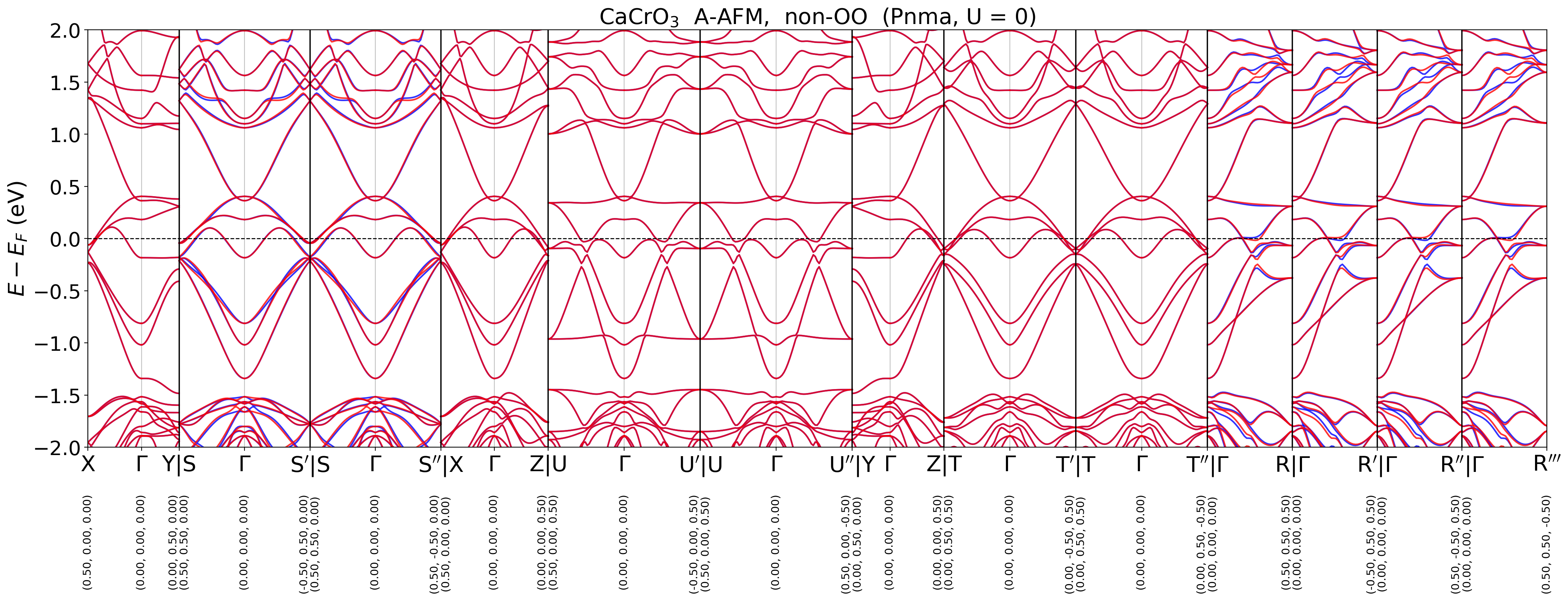}
    \caption{Spin-resolved band structure of the (Pnma) A-AFM phase (U=0). The leading altermagnetic spin-splitting term has ($k_x,k_y$) symmetry, producing a finite splitting along ($\Gamma-S=(q,q,0)$), while the remaining high-symmetry directions are constrained by the corresponding spin-group operations.}
    \label{fig:SI_Pnma_AAFM_nonOO}
\end{figure}
\clearpage
\begin{figure}[H]
    \centering
    \includegraphics[width=1\linewidth]{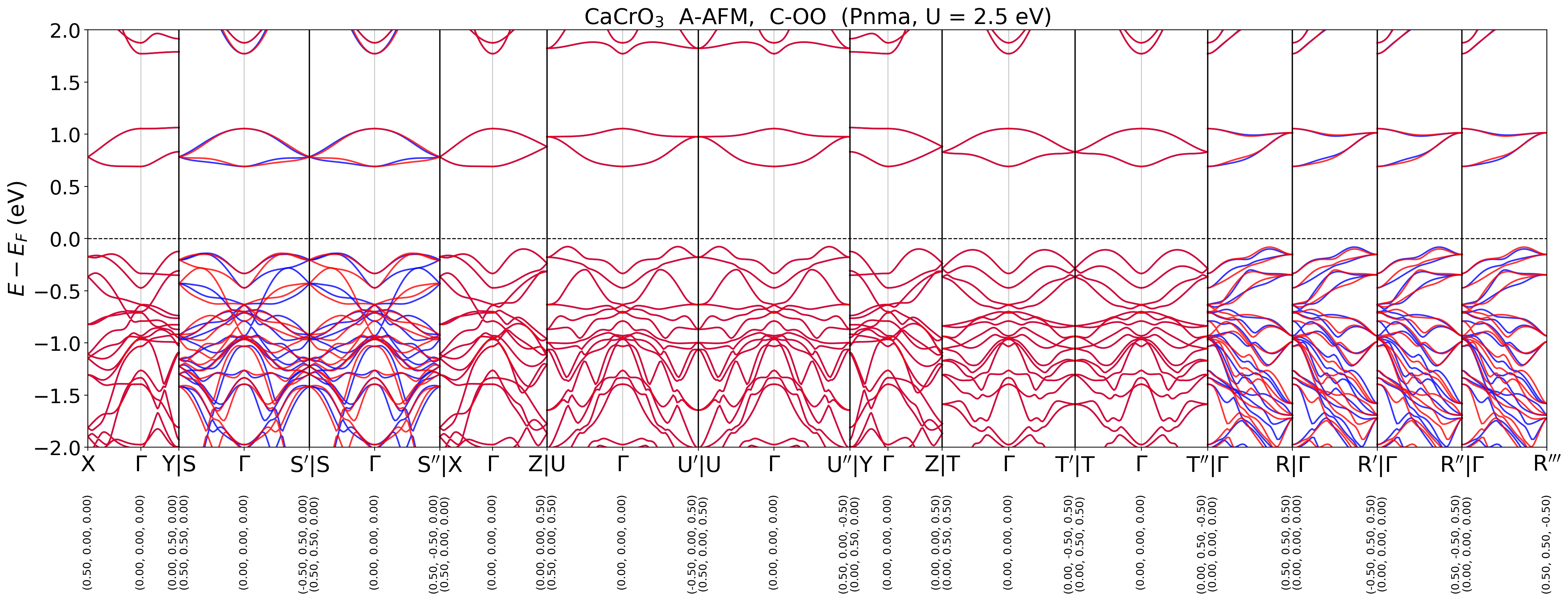}
    \caption{Spin-resolved band structure after orbital ordering (U=2.5). The characteristic splitting along ($\Gamma-S$) is preserved and its magnitude is modified by the orbital reconstruction.}
    \label{fig:SI_Pnma_AAFM_COO}
\end{figure}
\begin{figure}[H]
    \centering
    \includegraphics[width=1\linewidth]{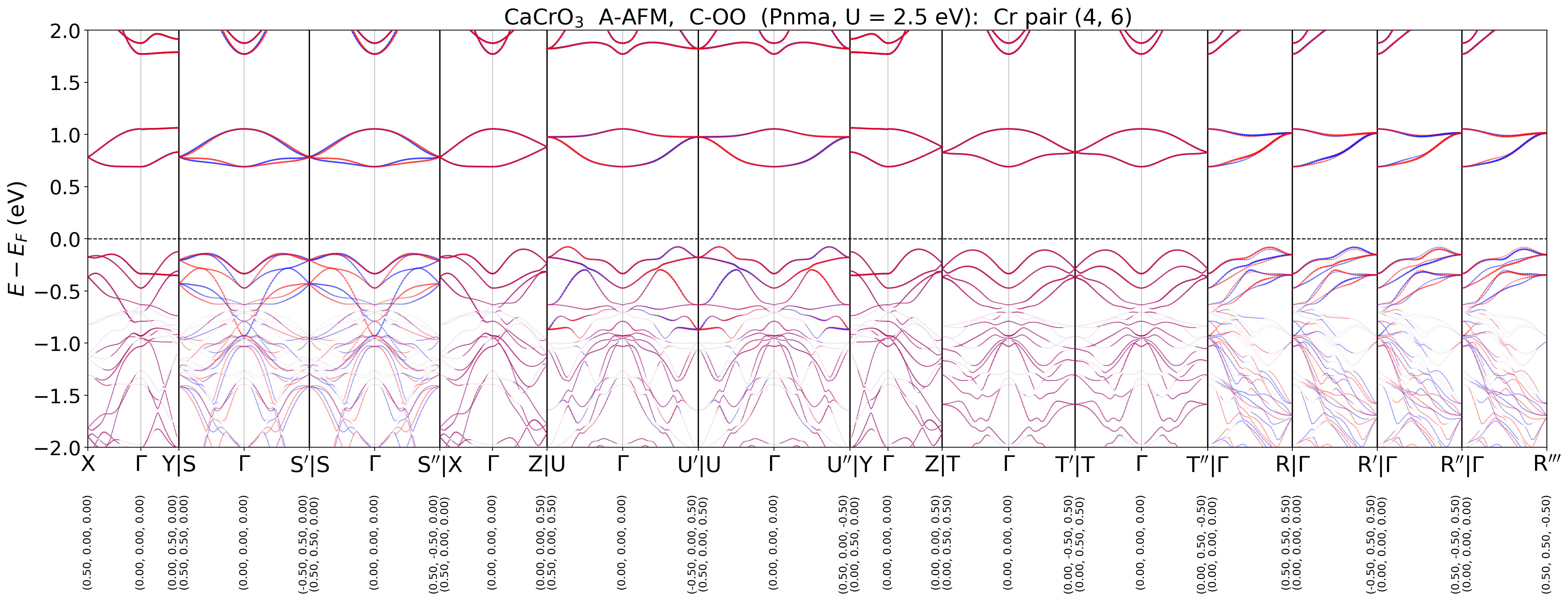}
    \caption{Band structure along the additional anti-altermagnetic ($\Gamma-U$) path at U=2.5. The projection onto Cr atoms 1 and 3 shows the compensated atom-resolved character of the bands along this direction, despite the absence of a net conventional spin splitting. Showing Antialtermagnetism texture for this path.}
    \label{fig:SI_Pnma_AAFM_COO_proj}
\end{figure}
\clearpage

\subsection{$P2_1/c$ C-AFM}

\begin{figure}[H]
    \centering
    \includegraphics[width=1\linewidth]{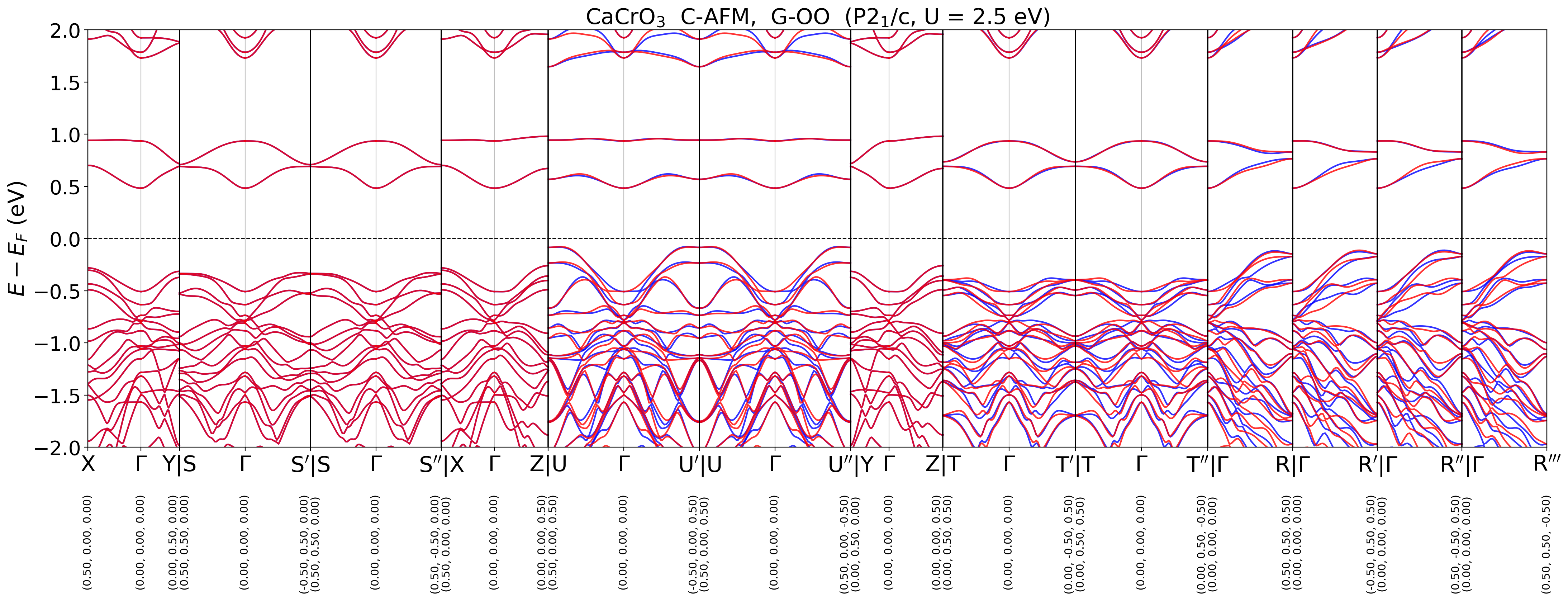}
    \caption{Spin-resolved band structure of the monoclinic ($P2_1/c$) C-AFM phase at $U=2.5$~eV. The symmetry lowering from $Pnma$ removes part of the orthorhombic constraints and allows the spin splitting to acquire a mixed momentum dependence, $\Delta(\mathbf{k})\simeq k_z(\alpha k_x+\beta k_y) = \alpha k_xk_z+\beta k_yk_z$. Consequently, finite spin splitting is allowed along both $\Gamma$--$U=(q,0,q)$ and $\Gamma$--$T=(0,q,q)$, whereas $\Gamma$--$S=(q,q,0)$ remains degenerate within the symmetry-enforced $k_z=0$ nodal plane. In contrast with the $Pnma$ case, the monoclinic distortion breaks the compensation between the previously equivalent layers.}
    \label{fig:SI_P21c_CAFM_GOO}
\end{figure}
\begin{figure}[H]
    \centering
    \includegraphics[width=1\linewidth]{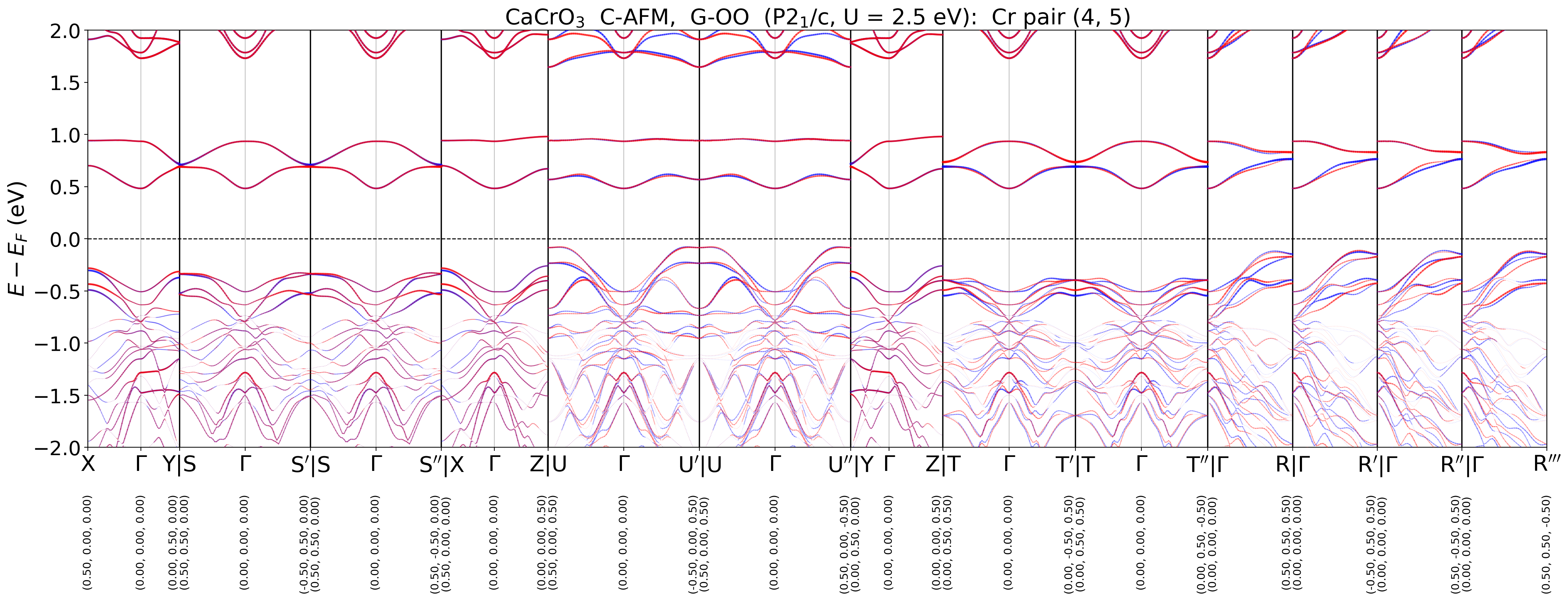}
    \caption{Band structure projected onto a single Cr pair (one inequivalent $ac$ layer) in the $P2_1/c$ C-AFM (G-OO) phase at $U=2.5$~eV. While $P2_1/c$ symmetry retains the $k_z=0$ nodal plane (and $k_z$ nodal line) in the bulk altermagnetic channel, the layer-projected anti-altermagnetic splitting ($s+k_xk_y$) has no symmetry-enforced nodal planes and reveals compensated spin-polarized states even along paths such as $\Gamma$--$S$ where the bulk splitting vanishes.}
    \label{fig:SI_P21c_CAFM_GOO_proj}
\end{figure}
\clearpage

\subsection{$P2_1/c$ A-AFM}

\begin{figure}[H]
    \centering
    \includegraphics[width=1\linewidth]{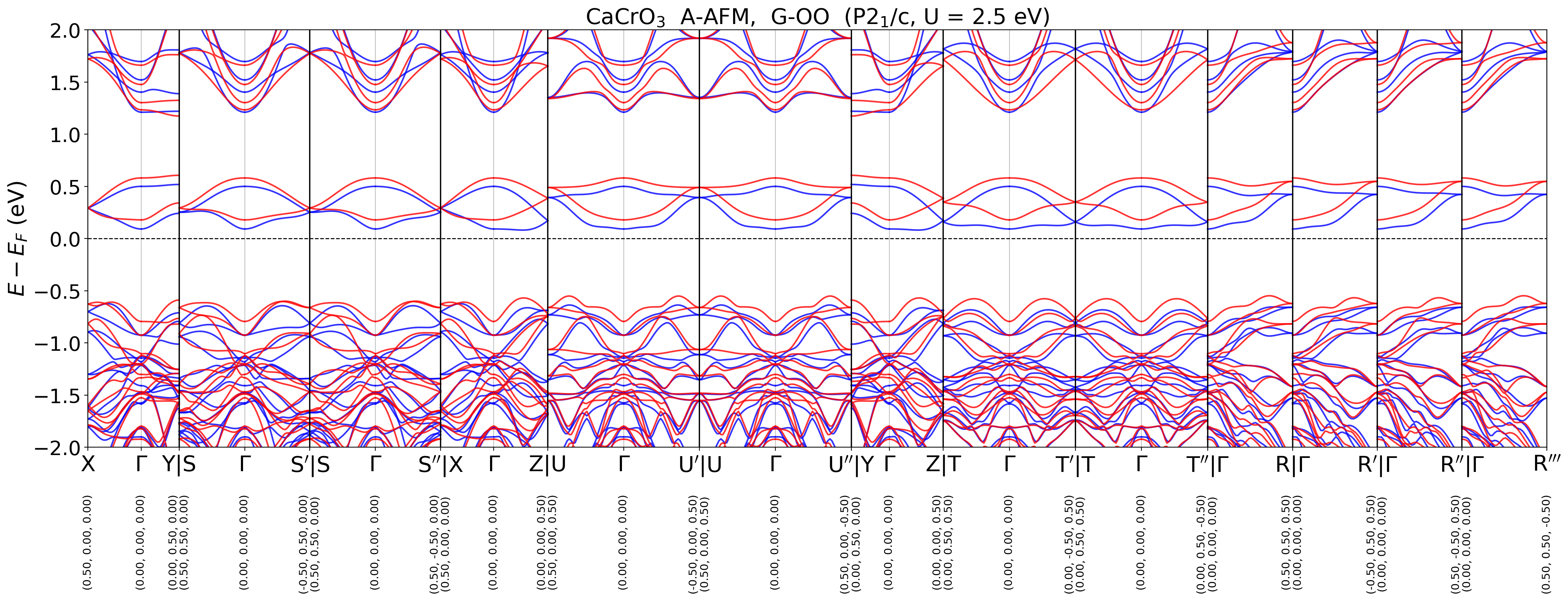}
    \caption{Spin-resolved band structure obtained from the A-AFM initialization in the monoclinic ($P2_1/c$) G-OO structure at $U=2.5$~eV. Because $P2_1/c$ splits the opposite-spin sublattices into crystallographically inequivalent Cr orbits ($2c$ and $2d$), no symmetry operation connects them and the state becomes a fully compensated ferrimagnet (with zero net moment enforced by the insulating electron count rather than by symmetry). Consequently, there are no symmetry-enforced nodal planes and spin splitting occurs throughout the Brillouin zone, including at $\Gamma$, corresponding to a $\Gamma$-split ferrimagnetic band structure rather than an altermagnetic texture.}
    \label{fig:SI_P21c_AAFM_GOO}
\end{figure}
\clearpage